\documentclass[11pt,a4paper]{article}
\usepackage[a4paper,margin=2.5cm]{geometry}
\usepackage[T1]{fontenc}
\usepackage{lmodern}
\usepackage{amsmath,amssymb,graphicx,booktabs,multirow,xspace}
\usepackage[dvipsnames]{xcolor}
\usepackage{setspace}
\usepackage[numbers,sort&compress,square]{natbib}
\usepackage{pdfpages}
\usepackage[labelfont=bf]{caption}
\usepackage{hyperref}
\hypersetup{colorlinks=true, urlcolor=black, citecolor=blue, linkcolor=black}
\newcommand{\gtwo}{g^{(2)}}

\begin{document}

{\raggedright\hyphenpenalty=10000\exhyphenpenalty=10000\noindent\LARGE\bfseries Emission Polarization as a Rapid Screening Tool for the Single-Photon Purity of Room-Temperature Emitters in Drop-Cast Hexagonal Boron Nitride\par}
\bigskip
\noindent Ozan Ar{\i}*\par
\medskip
{\small\noindent Institute of Nuclear Sciences, Hacettepe University, 06800 Ankara, T\"urkiye\\
E-mail: ozanari@hacettepe.edu.tr\\
ORCID: \url{https://orcid.org/0000-0002-9252-9977}\par}
\bigskip

\noindent\textbf{Abstract}\par\smallskip
\noindent Hexagonal boron nitride (hBN) hosts bright room-temperature single-photon emitters, which drop-casting produces in large numbers. However, only a small fraction of them reaches a high single-photon purity, and identifying this fraction requires a Hanbury Brown--Twiss (HBT) measurement for each candidate. In this work, polarization-resolved photoluminescence spectroscopy is evaluated as a pre-screening method for the single-photon purity. The method relies on the fact that uncorrelated background light both lowers the polarization visibility of the zero-phonon line (ZPL) and raises the zero-delay value of the second-order correlation function, $\gtwo(0)$. The polarization of 84 emitters is analyzed, and $\gtwo(\tau)$ is measured for 11 of them. For the eight emitters with a highly polarized ZPL, the emission visibility $V$ estimates the measured $\gtwo(0)$ through $1-V^{2}$ (Pearson $r = 0.91$), and, in a retrospective analysis, eight analyzer settings (24~s) reproduce this pre-selection. A bright emitter shows that one saturable dipole on an uncorrelated background explains both its power-dependent $\gtwo(0)$ and its partial polarization, whereas a blinking emitter shows that both measurements must be compared at equal pulse energy. Emission polarization can therefore reduce the number of HBT measurements needed to identify high-purity hBN emitters.

\section{Introduction}
\label{sec:intro}

Single-photon sources are key building blocks for quantum information technologies, including quantum key distribution, linear optical quantum computing, and quantum metrology \cite{Eisaman2011,Aharonovich2016}. Among the solid-state platforms, optically active defects in hexagonal boron nitride (hBN) have attracted considerable interest since the first demonstration of room-temperature single-photon emission from hBN monolayers and multilayers \cite{Tran2016,Martinez2016}, and they are now studied extensively for quantum optics applications \cite{Caldwell2019,Montblanch2023,Mai2025}. Owing to the large bandgap of hBN ($\approx$6~eV) \cite{Caldwell2019}, these defects emit bright, linearly polarized single photons over a broad spectral range, and their quantum nature is preserved up to 800~K \cite{Kianinia2017}. As a result, hBN emitters have been successfully employed in free-space quantum key distribution implementations operating at ambient conditions \cite{Samaner2022,AlJuboori2023}, two-photon interference has been demonstrated at cryogenic temperatures \cite{Fournier2023,Gerard2026}, and their spectral and coherence properties have been extensively investigated both at cryogenic and at room temperature \cite{Sontheimer2017,Ari2025,MartinezPons2026}.

\begin{figure}[t!]
\centering
\includegraphics[width=\textwidth]{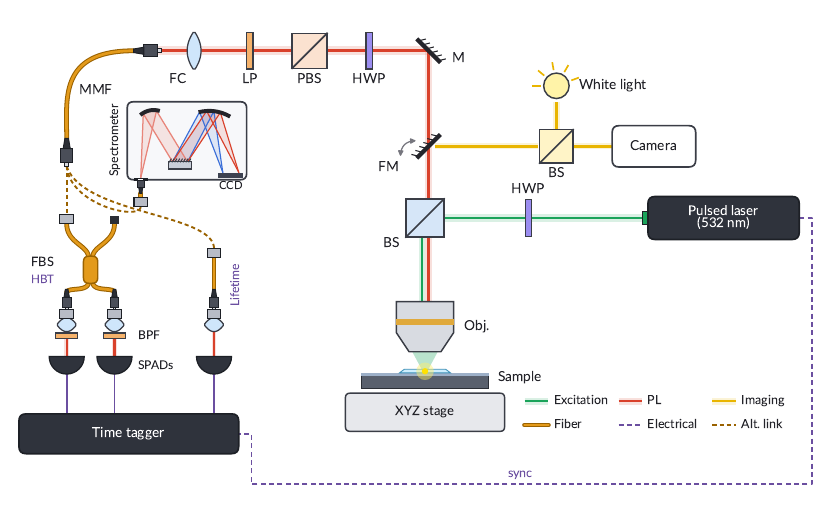}
\caption{Schematic of the confocal micro-PL setup. The MMF output is connected to the spectrometer, the fiber beam splitter (HBT), or the lifetime arm (dashed: alternative connections). FM: Flip Mirror; M: Mirror; HWP: Half-wave Plate; BS: Non-polarizing Beam Splitter; Obj.: Microscope Objective with 0.8 NA; PBS: Polarizing Beam Splitter; LP: Long-pass Filter; FC: Fiber Coupler; MMF: Multimode Fiber; FBS: Fiber Beam Splitter; BPF: Band-pass Filter; SPAD: Single-photon Avalanche Diode.}
\label{fig:setup}
\end{figure}

Despite these advantages, the single-photon purity of an individual hBN emitter, quantified by the zero-delay value of the second-order correlation function $\gtwo(0)$, varies strongly from emitter to emitter. Defects in hBN are often surrounded by spectrally overlapping fluorescence from the host flake, nearby emitters, and the substrate, which contributes uncorrelated photons to the detection channels and increases $\gtwo(0)$ \cite{Grosso2017,Brouri2000}. In addition, the photodynamics of hBN emitters involve shelving states and blinking on timescales from nanoseconds to milliseconds \cite{Bommer2019,Boll2020,Patel2022}, which complicates the normalization of the measured correlation functions and leads to intensity fluctuations on long timescales \cite{Jones2023}. Furthermore, the emitters may blink, dim, or bleach under illumination \cite{Li2023}, so that their properties can change between consecutive measurements. A reliable assessment of the purity, therefore, requires time-consuming Hanbury Brown--Twiss (HBT) measurements, which limits the number of emitters that can be characterized in practice.

This bottleneck is particularly relevant for scalable fabrication routes. Drop-casting of hBN nanoflakes from commercial dispersions, for instance, produces a large number of optically active sites on arbitrary substrates without lithography or irradiation; however, only a minority of the photoluminescent flakes host emitters with high single-photon purity, and the yield depends on the solvent and on the source material \cite{Kretzschmar2024}. Machine-learning classification of sparse coincidence data can shorten the HBT measurement itself \cite{Kudyshev2020}, but each candidate still has to be measured in the HBT setup. A fast optical criterion that identifies the high-purity emitters before the HBT measurements would therefore make such fabrication routes considerably more practical.

The polarization of the emitted light provides complementary information. The ZPL emission of a single hBN defect originates from a linear transition dipole, which results in an almost fully linearly polarized emission \cite{Tran2016,Exarhos2017}, whereas the uncorrelated background from the host flake, nearby emitters, and the substrate is expected to be weakly polarized; in our samples, the featureless background shows an emission visibility of at most 0.02 (Experimental Section). The excitation polarization, on the other hand, is determined by the absorption process, which, for off-resonant excitation, may involve higher-lying excited states and leads to a misalignment between the excitation and emission dipoles \cite{Jungwirth2017,Exarhos2017,Wigger2019}. Polarization-resolved measurements have been used to determine the dipole orientations with respect to the crystal axes \cite{Exarhos2017,Kumar2024,Zhong2024}, to follow the time evolution of the emission polarization after excitation \cite{Kumar2024,Samaner2025}, to reveal a rotation of the transition dipole across the vibronic band \cite{Pacal2026}, and to improve the single-photon purity by aligning the excitation polarization with the absorption dipole \cite{Kumar2024}; however, apart from an association between the excitation polarization and the purity reported for a few carbon-nanotube emitters in microcavities \cite{Ishii2018}, a quantitative connection between the measured polarization visibility and $\gtwo(0)$ across a set of emitters has not been established.

In this work, we propose emission-polarization-resolved spectroscopy as such a screening criterion for room-temperature emitters in drop-cast hBN flakes and test it against photon-correlation measurements. We analyze the excitation and emission polarization of 84 emitters and, for 11 of them, the second-order photon correlation function measured with an HBT interferometer under picosecond pulsed excitation, using the confocal setup shown in Figure~\ref{fig:setup}. The power dependence of $\gtwo(0)$ and of the count rate of a bright emitter shows that a single saturable dipole superimposed on an uncorrelated background quantitatively describes the measured photon statistics, including a gradual dimming of the emitter during the measurements. Our analysis further shows that, for emitters with a highly polarized ZPL, the emission polarization visibility around the ZPL is correlated with the measured $\gtwo(0)$ and could be used to select high-purity emitters prior to the HBT measurements. Finally, the measurements on an emitter with a long photoluminescence (PL) lifetime show that photon bunching strongly affects the commonly used normalization of $\gtwo(\tau)$ and that the apparent bright-state fraction is primarily determined by the incident pulse energy rather than the average excitation power. Our study thus shows that a measurement recorded routinely during emitter characterization can rank hBN emitters before photon-correlation measurements, and it quantifies the accuracy and the limits of this ranking.

\section{Results and Discussion}
\label{sec:results}

\subsection{Emission polarization and photon statistics}
\label{sec:theory}
In the polarization series, the excitation or emission HWP was rotated by an angle $\theta$, which rotates the linear polarization by $2\theta$, and the intensity at each wavelength $\lambda$ was fitted by the linear model
\begin{equation}
I(\lambda,\theta) = a(\lambda) + b(\lambda)\cos 4\theta + c(\lambda)\sin 4\theta ,
\label{eq:pol}
\end{equation}
from which the polarization visibility $V = \sqrt{b^{2}+c^{2}}/a$ and the dipole orientation $\phi = \tfrac{1}{2}\arg(b + \mathrm{i}c)$ were obtained. The visibility of a spectral window was calculated as the visibility of the window-integrated intensity, $|\sum(b + ic)|/\sum a$, which accounts for a rotation of the dipole axis within the window. To characterize the dipole itself, a line-only visibility was obtained from the maximum ($a+M$) and minimum ($a-M$) spectra after subtracting a constant local baseline averaged over 4--8~nm on both sides of the ZPL, where $M=\sqrt{b^{2}+c^{2}}$.

Since all emitters exhibit photon bunching on microsecond timescales, $\gtwo(0)$ is reported as $g_0/\bar{g}_{\pm1}$ (Equation~\eqref{eq:gk}, Experimental Section), the zero-delay area normalized to the mean area of the adjacent peaks, which, under the condition stated below, corresponds to the single-photon purity during the bright periods of the emitter; emitters with $\gtwo(0) < 0.5$ are referred to as single-photon emitters. If the emitter and the uncorrelated contribution fluctuate together on timescales long compared with the repetition period, for example through blinking of the emitter together with its local environment or slow intensity fluctuations, $g_0$ and $\bar g_{\pm1}$ are multiplied by the same factor $B = \langle I^{2}\rangle/\langle I\rangle^{2} \geq 1$; the ratio $g_0/\bar g_{\pm1}$ is then independent of these fluctuations, and the time-averaged emission visibility refers to the same signal fraction (Supporting Information, Section~S3.1). This also accounts for the measurements with $g_0 > 1$ (Table~S3).

If the emission of a single dipole with intensity $S$ is mixed with an uncorrelated contribution $C$ (dark counts, background fluorescence, or an ensemble of weak emitters), the zero-delay value becomes \cite{Brouri2000}
\begin{equation}
\gtwo(0) = 1 - \rho^{2}, \qquad \rho = \frac{S}{S + C},
\label{eq:rho}
\end{equation}
where $\rho$ is the fraction of the detected photons emitted by the dipole. If the dipole emission has a visibility $V_{\mathrm{d}}$ and the uncorrelated contribution is unpolarized, the measured emission visibility is $V_{\mathrm{em}} = \rho V_{\mathrm{d}}$, and Equation~\eqref{eq:rho} predicts
\begin{equation}
\gtwo_{\mathrm{pred}}(0) = 1 - \left(V_{\mathrm{em}}/V_{\mathrm{d}}\right)^{2} \simeq 1 - V_{\mathrm{em}}^{2},
\label{eq:pred}
\end{equation}
where a fully polarized dipole is given with $V_{\mathrm{d}}=1$. The acquisition and analysis details are given in the Experimental Section and in the Supporting Information.

\subsection{Spectral and polarization properties}
\label{sec:spectral}
\begin{figure}[!htbp]
\centering
\includegraphics[width=\textwidth]{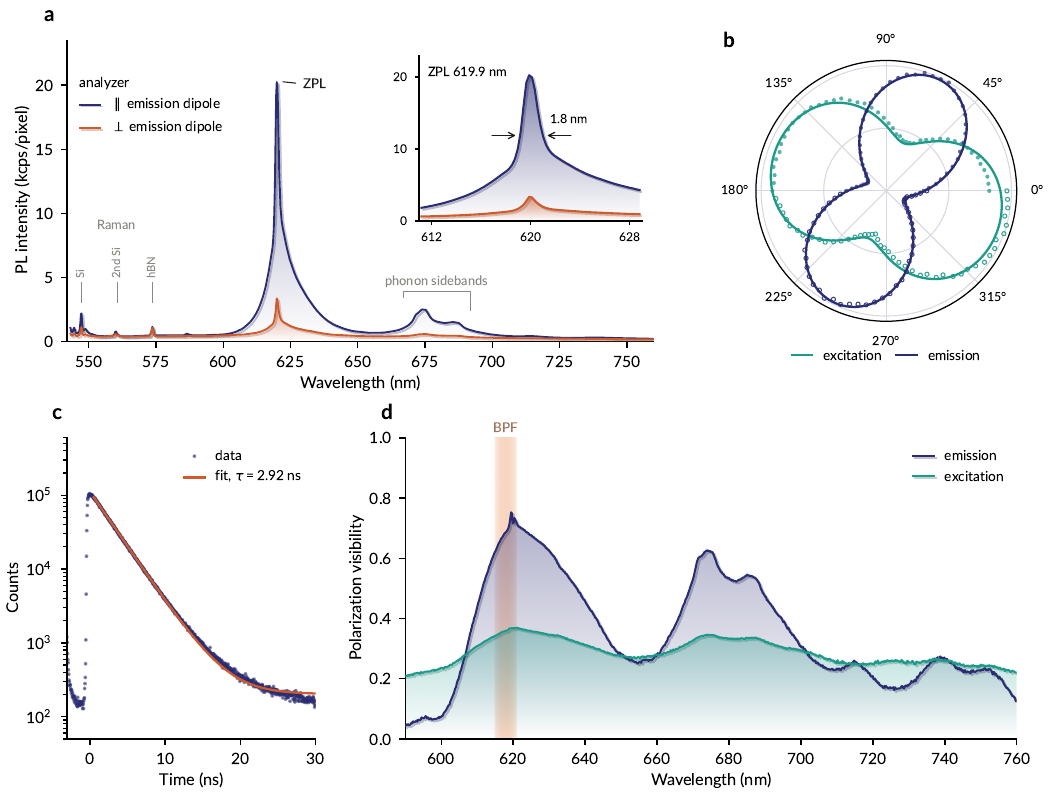}
\caption{All panels drift-corrected. (a) PL spectra of E9 with the emission analyzer parallel and perpendicular to the dipole (279~$\mu$W). The inset shows the ZPL with its FWHM. (b) ZPL intensity (619.9 $\pm$ 1.5~nm) versus excitation and emission polarization angle; filled (open) symbols: first (second) half of the series. Solid lines: $\cos^{2}$ (emission) and saturable-dipole (excitation) fits. (c) PL decay with a single-exponential fit. (d) Spectral dependence of the emission and excitation polarization visibility; shaded band: BPF window of the HBT detectors.}
\label{fig:spectral}
\end{figure}

Figure~\ref{fig:spectral}a shows the polarization-resolved PL spectra of the brightest emitter (E9; camera image in Figure~S4), recorded with the emission analyzer parallel and perpendicular to the emission dipole. The spectrum consists of a sharp ZPL at 619.9~nm and optical phonon sidebands detuned by approximately 160~meV and 190~meV from the ZPL, as typically observed for visible hBN emitters \cite{Vuong2016,Feldman2019}. The weak sharp lines at 547~nm, 561~nm, and 574~nm are the first- and second-order Raman lines of the Si substrate \cite{Temple1973} and the E$_{2g}$ Raman line of hBN \cite{Reich2005}, respectively. The ZPL emission is strongly modulated by the emission analyzer, while the excitation polarization dependence of the same line is much weaker (Figure~\ref{fig:spectral}b). The excitation and emission dipoles are misaligned by 86$^\circ$. In contrast to the emission, the excitation dependence is not described by a $\cos^{2}$ function: the maxima are flattened and the minima are sharpened, and the same distortion is observed over the whole spectrum. This shape is expected for a saturated absorption dipole. A fit with a saturable absorption dipole under pulsed excitation, $I \propto 1 - \exp\{-X_{0}[\varepsilon + \cos^{2}(\phi - \phi_{\mathrm{ex}})]\}$, the same saturation law as used for the power dependence below, describes the data with a pulse energy of 1.9 times the saturation energy at the absorption maximum and yields a visibility of the absorption dipole of $\approx$0.62, considerably higher than the apparent excitation visibility (0.38). Saturation therefore reduces the apparent excitation visibilities without affecting the dipole orientations, and the fitted absorption visibility is approximate, since part of the excitation modulation is of instrumental origin (Section~\ref{sec:cohortpol}); a second harmonic indicative of absorption saturation is significant in 47 of the 84 excitation series (Supporting Information, Section~S1). In addition, the PL intensity decreased by 24\% (emission) and 43\% (excitation) during the polarization series of E9; this drift was corrected by a linear trend (Figure~S5). The PL decay of E9 measured under pulsed excitation is well described by a single exponential with a lifetime of $\tau_{\mathrm{r}} = 2.92$~ns (Figure~\ref{fig:spectral}c), which enters the estimates of re-excitation and of the relaxation between pulses in Section~\ref{sec:e9}.

The spectral dependence of the visibility shows that the emission polarization, unlike the excitation polarization, follows the fraction of light emitted by the dipole (Figure~\ref{fig:spectral}d). The emission visibility reaches 0.75 at the ZPL and 0.71 within the band-pass window of the HBT detectors (614.9--621.0~nm; 0.70 within $\pm5$~nm of the ZPL, Table~\ref{tab:emitters}), follows the phonon sidebands, and drops towards the spectral regions dominated by the background. In contrast, the excitation visibility is nearly constant (0.24--0.37) over the whole spectrum, including the background regions, consistent with an instrumental contribution to the excitation polarization (Section~\ref{sec:cohortpol}). The excitation polarization therefore does not discriminate the emitter from its surroundings, whereas the emission polarization is sensitive to the fraction of light emitted by the dipole. A decrease of the visibility away from the ZPL may also arise from a rotation of the transition dipole across the vibronic band, which has recently been reported for hBN emitters at room temperature as a consequence of the breakdown of the Condon approximation \cite{Pacal2026}. For E9, however, the emission dipole axis remains within 5$^\circ$ of its ZPL orientation from the ZPL to the phonon sidebands at 690~nm, so that the decrease of the visibility in Figure~\ref{fig:spectral}d reflects the increasing contribution of the unpolarized background. Among the other HBT emitters, the axis deviates from the ZPL orientation by up to 66$^\circ$ within 30~nm of the ZPL; however, within $\pm 5$~nm of the ZPL, this rotation reduces the window visibility by less than 3\% for all emitters, which supports the use of a narrow spectral window around the ZPL for the estimation of the purity. We note that the CCD pixels at the ZPL maximum of E9 are saturated in part of the spectra (flat-topped at $\approx$57,700 counts), which artificially reduces the visibility of these pixels. These pixels are excluded (interpolated in Figure~\ref{fig:spectral}d); the line-only excitation visibility of 0.38 is obtained from the unsaturated pixels of the ZPL, and the emission visibility changes by less than 0.01 (Supporting Information, Section~S1.4).

\subsection{Power-dependent photon statistics of a bright emitter}
\label{sec:e9}
\begin{figure}[!htbp]
\centering
\includegraphics[width=\textwidth]{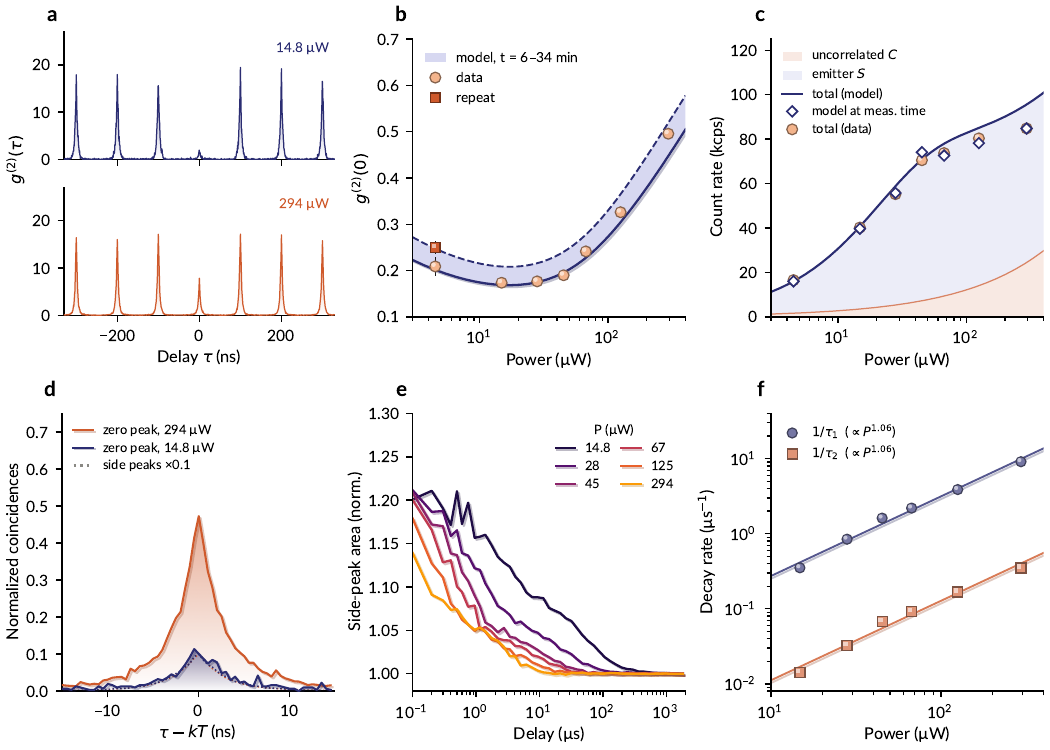}
\caption{(a) Coincidence histograms of E9 at 14.8 and 294~$\mu$W (10~MHz). (b) $\gtwo(0)$ and (c) count rate versus power with the model of Equation~\eqref{eq:model}; solid (dashed) line: beginning (end) of the series; square: repeated measurement; diamonds: model at the measurement times; shaded areas in (c): emitter and uncorrelated contributions. (d) Zero-delay peak normalized to the adjacent peaks (dotted: adjacent peaks $\times$0.1). (e) Normalized side-peak areas versus delay and (f) power dependence of the bunching decay rates.}
\label{fig:g2}
\end{figure}

To understand the origin of the residual multi-photon contribution, the photon statistics of E9 were measured at seven average excitation powers between 4.5~$\mu$W and 294~$\mu$W at a repetition rate of 10~MHz. As shown in Figure~\ref{fig:g2}a, the zero-delay peak is strongly suppressed with respect to the adjacent peaks at low power and increases at high power. The measured $\gtwo(0)$ (Figure~\ref{fig:g2}b) reaches a minimum of $0.174 \pm 0.012$ at 14.8~$\mu$W without any background correction and increases to $0.496 \pm 0.011$ at 294~$\mu$W, while the total count rate saturates at 85~kcounts/s (Figure~\ref{fig:g2}c).

Two mechanisms can increase $\gtwo(0)$ with power under pulsed excitation: re-excitation of the emitter within a single laser pulse, which has been reported for hBN emitters under pulsed excitation \cite{MartinezPons2026}, and an uncorrelated contribution that grows faster than the saturating emission of the dipole. Re-excitation produces two photons from the same emitter within one pulse and leads to a narrow dip, with a width set by the pulse duration, at the center of the zero-delay peak \cite{Fischer2017}. Such a dip is not resolvable with our instrument response of $\approx$0.5~ns; however, for a pulse duration below 100~ps and $\tau_{\mathrm{r}} = 2.9$~ns, the probability of re-excitation within a pulse is of the order of $t_{\mathrm{pulse}}/\tau_{\mathrm{r}} \lesssim 0.03$ \cite{Fischer2017}, far too small to account for $\gtwo(0) = 0.50$. Uncorrelated photons, in contrast, produce a zero-delay peak with the same cusp-like shape as the adjacent peaks. As shown in Figure~\ref{fig:g2}d, the zero-delay peak at high power has a cusp-like shape with a slightly slower decay ($\approx$4~ns) than the adjacent peaks ($\approx$3.1~ns), which indicates coincidences between the dipole and an independent, uncorrelated emission with a longer decay time. A second single emitter with a different saturation power can also produce a $\gtwo(0)$ that increases with power, up to a limit of 0.5; however, a model of two independent saturable emitters fitted to the count rates and the $\gtwo(0)$ values describes the data poorly ($\chi^{2}/\mathrm{dof} \geq 10.7$; Supporting Information, Section~S4), whereas the model described below is consistent with the data.

We, therefore, model the detected signal as the emission of a saturable dipole $S$ superimposed on an uncorrelated contribution $C$,
\begin{equation}
S(P,t) = A\,(1+\kappa t)\left[1 - e^{-P/P_{\mathrm{sat}}}\right], \qquad C(P) = B P^{\,n},
\label{eq:model}
\end{equation}
where $P$ is the average excitation power, $P_{\mathrm{sat}}$ is the saturation power of the emitter for pulsed excitation with full relaxation between the pulses, at which the excitation probability per pulse reaches $1-e^{-1}$, and the linear term $\kappa t$ accounts for a gradual dimming of the emitter during the measurement series. Such gradual changes in brightness under illumination are common for hBN emitters \cite{Li2023}, and the dimming is directly visible in the data: the count rate at 4.5~$\mu$W dropped from 16.5 to 12.5~kcounts/s between the beginning and the end of the series, while the count rate remained stable within each measurement. The total count rate $R = S + C + R_{\mathrm{dark}}$ and $\gtwo(0)$ from Equation~\eqref{eq:rho} were fitted simultaneously to all measurements (Supporting Information, Section~S4), which yields $A = 74.7 \pm 1.3$~kcounts/s, $P_{\mathrm{sat}} = 20.1 \pm 0.5$~$\mu$W (a pulse energy of 2.0~pJ), $\kappa = -0.77 \pm 0.06$~\%/min, and $n = 0.65 \pm 0.02$ with $\chi^{2}/\mathrm{dof} = 1.3$; the rational saturation form $P/(P+P_{\mathrm{sat}})$ describes the count rates less well ($\chi^{2}/\mathrm{dof} = 4.1$) but gives a similar exponent ($n = 0.66$). The sub-linear power dependence of $C$ is consistent with an ensemble of weaker emitters with distributed saturation powers. As shown in Figures~\ref{fig:g2}b and \ref{fig:g2}c, the model reproduces both the minimum and the increase of $\gtwo(0)$ as well as the saturation of the count rate. To test the predictive power of the model, each measurement was left out of the fit and predicted from the remaining ones; all predictions agree with the measured values within 0.024, corresponding to at most 1.6 standard errors. In particular, the higher $\gtwo(0) = 0.250 \pm 0.015$ of the repeated measurement at 4.5~$\mu$W is reproduced by the dimming of the emitter at an unchanged uncorrelated background (fit 0.247, leave-one-out prediction 0.226).

The model allows the signal fraction to be estimated at the pulse energy of the polarization series, which was recorded at 80~MHz (3.5~pJ at 279~$\mu$W). Since the repetition period at 80~MHz (12.5~ns) is long compared with the decay times of the dipole and of the uncorrelated emission ($\approx$3 and $\approx$4~ns), both contributions respond to the individual pulses and $\rho$ depends on the pulse energy rather than on the average power; the polarization series therefore corresponds to 35~$\mu$W at 10~MHz. At this pulse energy, the model of Equation~\eqref{eq:model} yields $\rho = 0.91$ at the beginning of the $\gtwo$ series and 0.93 when the dimming is extrapolated back to the polarization measurements, which preceded the $\gtwo$ measurements by approximately 50~min. Comparing with the emission visibility of 0.71 within the detection band, $V_{\mathrm{em}} = \rho V_{\mathrm{d}}$ yields a dipole visibility of $V_{\mathrm{d}} \approx$ 0.76--0.78, in agreement with the line-only visibility of E9 itself (0.77). The emission polarization and the photon statistics of E9 therefore provide a consistent picture of a partially polarized dipole diluted by an uncorrelated background. Accordingly, Equation~\eqref{eq:pred} with $V_{\mathrm{d}} = 0.77$ gives $1 - (0.70/0.77)^{2} = 0.17$ for the visibility within $\pm5$~nm, in agreement with $\gtwo(0) = 0.177 \pm 0.011$ measured at a similar pulse energy (2.8~pJ), whereas the approximation $V_{\mathrm{d}} = 1$ overestimates $\gtwo(0)$ for this emitter. The approximation therefore requires a highly polarized ZPL, which can be verified from the line-only visibility of the polarization series without photon-correlation measurements.

The correlation measurements also reveal the photodynamics of the emitter. The areas of the side peaks exceed the uncorrelated level by about 20\% at short delays and decay to unity on microsecond timescales (Figure~\ref{fig:g2}e), which is a signature of shelving into one or more metastable states \cite{Boll2020,Patel2022}. The decay is described by two exponential components, $g(\tau) = 1 + C_1 e^{-\tau/\tau_1} + C_2 e^{-\tau/\tau_2}$, with a total amplitude $C_1+C_2$ of 0.20--0.23 that is nearly independent of the excitation power. Both decay rates increase linearly with the excitation power (Figure~\ref{fig:g2}f), from $\tau_1 = 2.85$~$\mu$s and $\tau_2 = 70$~$\mu$s at 14.8~$\mu$W to $\tau_1 = 0.11$~$\mu$s and $\tau_2 = 2.9$~$\mu$s at 294~$\mu$W, with a power-law exponent of 1.06 for both components. A power-independent bunching amplitude together with linearly increasing decay rates is consistent with an optically driven population and depopulation of the metastable states~\cite{Patel2022}.

\subsection{Emission polarization as a predictor of the single-photon purity}
\label{sec:cohortpol}
\begin{figure}[!htbp]
\centering
\includegraphics[width=\textwidth]{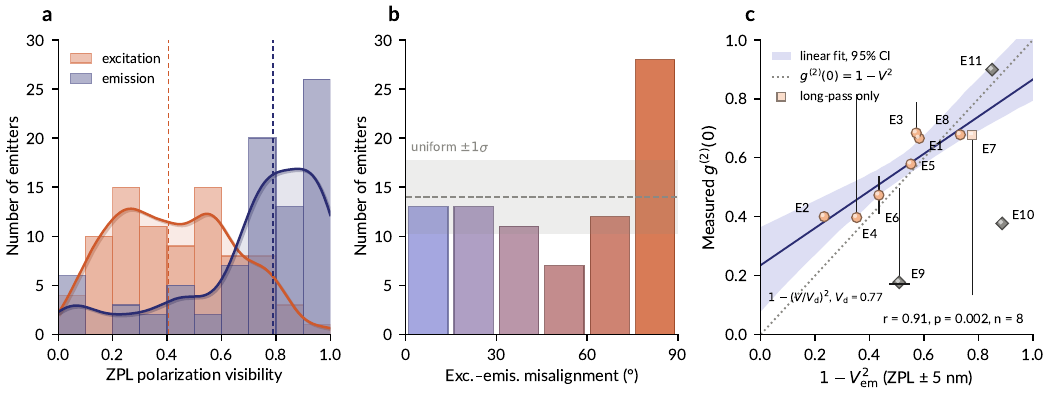}
\caption{(a) Distributions of the drift-corrected line-only ZPL visibility (84 emitters) with kernel density estimates and medians (dashed). (b) Excitation--emission misalignment (indicative; see text); dashed line and gray band: uniform distribution $\pm1\sigma$. (c) Measured $\gtwo(0)$ versus $1-V_{\mathrm{em}}^{2}$ ($\pm 5$~nm window); circles: emitters with a line-only visibility of at least 0.8, using the measurement closest in pulse energy and time to the polarization series; square: E7 (measured with the long-pass filter only); diamonds: E9, E10, and E11 (line-only visibility below 0.8); bar: Equation~\eqref{eq:pred} for E9 with $V_{\mathrm{d}} = 0.77$. Error bars: range of all measurements of an emitter (not a statistical uncertainty; the statistical uncertainties are 0.01--0.02 for $\gtwo(0)$ and 0.002--0.02 for $V_{\pm5}$); dotted line: $\gtwo(0) = 1-V_{\mathrm{em}}^{2}$; shaded band: 95\% confidence band of a linear fit.}
\label{fig:cohort}
\end{figure}

To evaluate the polarization properties on a larger scale, all 84 emitters with ZPLs between 557~nm and 723~nm were analyzed; the broad ZPL distribution (Figure~S6) reflects the large variety of color centers in hBN \cite{Sajid2020}. Five further emitters were excluded since their ZPL coincided with a Raman line of hBN or Si (three emitters) or lay at the edge of the recorded spectral range (two emitters); for the retained emitters close to the hBN Raman line, masking the line changes $V_{\pm5}$ by at most 0.02 (Supporting Information, Section~S1.7). As shown in Figure~\ref{fig:cohort}a, the line-only emission visibility of the ZPL is high, with a median of 0.79 (interquartile range of 0.67--0.93), whereas the excitation visibility is considerably lower, with a median of 0.41 (0.25--0.57). The two visibilities are not correlated (Spearman coefficient of 0.00, $p = 0.97$). However, the excitation axes cluster around a common laboratory direction (axial mean of 157$^\circ$, mean resultant length of 0.42, Rayleigh test $p < 10^{-6}$), whereas the emission axes are uniformly distributed ($p = 0.11$). Since emitters on different flakes and samples cannot share a common absorption axis, this indicates an instrumental modulation of the excitation power with the excitation polarization, for example due to a polarization-dependent reflectance of the beam splitter. The excitation visibilities and the excitation--emission misalignments (median of 54$^\circ$; Figure~\ref{fig:cohort}b) are therefore only indicative, and we do not interpret their distributions further. The excitation-based prediction $1 - V_{\mathrm{ex}}^{2}$ is also not correlated with the measured $\gtwo(0)$ of the emitters used in Figure~\ref{fig:cohort}c ($r = -0.45$, $p = 0.26$), so that the excitation polarization is not a useful indicator of the emitter quality in our measurements, as expected, since the excitation polarization also reflects absorption saturation, absorption through higher-lying states, and the instrumental modulation (Sections~\ref{sec:spectral} and \ref{sec:cohortpol}).

\begin{table}[!htbp]
\caption{Properties of the HBT emitters (polarization values drift-corrected). $\lambda_{\mathrm{ZPL}}$: ZPL wavelength; $\tau_{\mathrm{r}}$: PL lifetime from the $\gtwo$ peak shape; $V_{\mathrm{line}}$: line-only emission (excitation) visibility; $V_{\pm5}$: emission visibility within $\pm 5$~nm of the ZPL; $\Delta\phi$: excitation--emission misalignment; $\gtwo(0)$: range of all measurements; $\gtwo_{\mathrm{c}}(0)$: measurement closest in pulse energy and time to the polarization series (Figure~\ref{fig:cohort}c).}
\medskip
\centering\renewcommand{\arraystretch}{1.15}\small
\begin{tabular}{lcccccccc}
\toprule
Emitter & $\lambda_{\mathrm{ZPL}}$ (nm) & $\tau_{\mathrm{r}}$ (ns) & $V_{\mathrm{line}}$ em. (exc.) & $V_{\pm5}$ & $\Delta\phi$ ($^\circ$) & $1-V_{\pm5}^{2}$ & $\gtwo(0)$ & $\gtwo_{\mathrm{c}}(0)$ \\
\midrule
E1  & 697.9 & 3.9 & 0.98 (0.55) & 0.65 & 33 & 0.58 & 0.65--0.68 & 0.67 \\
E2  & 563.8 & 3.8 & 0.93 (0.52) & 0.88 & 87 & 0.23 & 0.40 & 0.40 \\
E3  & 630.6 & 4.1 & 0.96 (0.75) & 0.65 & 5  & 0.57 & 0.68--0.79 & 0.68 \\
E4  & 663.6 & 4.5 & 0.93 (0.40) & 0.80 & 13 & 0.35 & 0.40--0.82 & 0.40 \\
E5  & 605.7 & 5.6 & 0.87 (0.14) & 0.67 & 70 & 0.55 & 0.57--0.59 & 0.58 \\
E6  & 621.7 & 3.7 & 0.88 (0.34) & 0.75 & 15 & 0.43 & 0.41--0.54 & 0.47 \\
E7  & 629.5 & 12  & 0.91 (0.56) & 0.47 & 38 & 0.78 & 0.13--0.68$^{\mathrm{a)}}$ & 0.68 \\
E8  & 597.5 & 5.1 & 0.87 (0.44) & 0.52 & 29 & 0.73 & 0.68 & 0.68 \\
E9  & 619.9 & 3.0 & 0.77 (0.38) & 0.70 & 86 & 0.51 & 0.17--0.50 & 0.18$^{\mathrm{c)}}$ \\
E10 & 610.3 & 5.3 & 0.35 (0.40) & 0.34 & 84 & 0.89 & 0.38$^{\mathrm{a)}}$ & 0.38$^{\mathrm{b,c)}}$ \\
E11 & 564.3 & 4.7 & 0.45 (0.28) & 0.39 & 25 & 0.85 & 0.90 & 0.90$^{\mathrm{c)}}$ \\
\bottomrule
\end{tabular}
\par\smallskip{\footnotesize\raggedright $^{\mathrm{a)}}$Without the 80~MHz values (overlapping peaks; not quantitative). $^{\mathrm{b)}}$Consistent with several dipoles within the excitation spot. $^{\mathrm{c)}}$Line-only visibility below 0.8 (see text).\par}
\label{tab:emitters}
\end{table}

After the polarization series, the coincidence histogram of each emitter was inspected in real time, and HBT measurements were recorded for the 11 emitters (E1--E11) whose histograms showed a zero-delay dip; no clear antibunching was observed for the other 73 emitters. These are not necessarily multi-photon sources, since weak or unstable emission also prevents a clear dip. Their emission visibility is, however, considerably lower than that of the HBT emitters (median $V_{\pm5}$ of 0.38 compared with 0.65, $p = 0.002$), and 52 of them have $V_{\pm5} < 0.5$, for which Equation~\eqref{eq:pred} predicts $\gtwo(0) > 0.75$, that is, only a shallow dip; they are also dimmer (median ZPL count rate of 3.5 compared with 13.9~kcounts/s; Supporting Information, Section~S6). Table~\ref{tab:emitters} summarizes the properties of the 11 emitters (individual measurements in Tables~S1 and S3). Since $\gtwo(0)$ depends on the pulse energy (see E9) and the emitters may change in time, each emitter is represented by the measurement closest in pulse energy and then in time to its polarization series; for E9, this is the measurement at 28~$\mu$W (2.8~pJ, compared with 3.5~pJ for the polarization series). For E1, E5, and E6, the 10- and 20-MHz measurements have the same pulse energy and are averaged; for E4, only measurements at lower pulse energies are available (Table~S3). For E7, this is a measurement without band-pass filter recorded 9~min after the polarization series, whereas its filtered measurements were recorded about 3~h later (see below); since this measurement also detects the emission outside the ZPL, using the full-spectrum visibility of E7 (0.13) instead of $V_{\pm5}$ lowers the correlation coefficient given below from 0.91 to 0.83, and excluding E7 gives 0.92 ($p = 0.004$, $n = 7$). Since the approximation $V_{\mathrm{d}} = 1$ in Equation~\eqref{eq:pred} requires a highly polarized ZPL (see E9), we apply it only to emitters with a line-only visibility of at least 0.8, a criterion that is evaluated from the polarization series alone. It is met by E1--E8 (0.87--0.98) and not by E9 (0.77), E11 (0.45), and E10 (0.35); since no emitter lies between 0.77 and 0.87, the result does not depend on the exact value of the criterion in this range, which was chosen a posteriori. For E9, the measured $\gtwo(0)$ agrees with Equation~\eqref{eq:pred} using its own $V_{\mathrm{d}}$ (see above). For E10, the weakly polarized ZPL together with a count rate several times higher than that of the other emitters (241~kcounts/s at 44~$\mu$W) is consistent with several emitters with different orientations within the excitation spot; for two orthogonal single dipoles, $\gtwo(0) = (1 - V^{2})/2 \approx 0.44$, close to the measured 0.38, and the high $\gtwo(0)$ of E11 (0.90) is consistent with several emitters or with a strongly diluted single emitter. For the eight emitters that meet the criterion, Figure~\ref{fig:cohort}c compares the measured $\gtwo(0)$ with the prediction of Equation~\eqref{eq:pred} using the emission visibility within $\pm 5$~nm of the ZPL, which corresponds to the bandwidth of the band-pass filters. The prediction follows the measured values with a Pearson correlation coefficient of 0.91 ($p = 0.002$; 95\% confidence interval 0.57--0.98; 0.87--0.94 when any single emitter is left out) and a Spearman coefficient of 0.81 ($p = 0.015$). The measured values deviate from the prediction by $+0.04$ on average with a root-mean-square deviation of 0.09; a linear fit gives a slope of $0.63 \pm 0.12$ and an intercept of $0.24 \pm 0.07$, with a 95\% prediction interval of $\pm 0.15$--0.17 for a new emitter over the observed range. Including E9 and E11 gives $r = 0.75$. The emitters with the most strongly polarized emission in the detection band (E2, E4, and E6) exhibit the lowest $\gtwo(0)$, whereas the emitters with a weakly polarized emission (E1, E3, E7, and E8) show $\gtwo(0)$ values above 0.6. The correlation persists for spectral windows of $\pm 3$~nm ($r = 0.88$) and $\pm 10$~nm ($r = 0.93$), whereas it weakens for a narrow $\pm 1.5$~nm window ($r = 0.79$), which excludes part of the background within the detection band, and for the full spectrum ($r = 0.74$), which includes background outside of it (Figure~S11). The time-averaged value $g_0$ does not follow the prediction ($r = 0.22$), as expected for common slow fluctuations of signal and background (Section~\ref{sec:theory}); in the opposite limit of a steady background, the bright-state purity derived from $g_0$ and $\bar g_{\pm1}$ gives $r = 0.92$ ($n = 7$; Supporting Information, Section~S3.1).

The remaining scatter has several origins that act in opposite directions. An incompletely polarized dipole emission ($V_{\mathrm{d}} < 1$, e.g., due to the high collection NA \cite{Jungwirth2016}; line-only visibilities of 0.87--0.98 for E1--E8 and 0.77 for E9) lowers the prediction $1 - (V_{\mathrm{em}}/V_{\mathrm{d}})^{2}$ below $1 - V_{\mathrm{em}}^{2}$, as shown quantitatively for E9, and a pulse energy of the HBT measurement that differs from that of the polarization series changes the uncorrelated contribution. In contrast, a dimming or blinking of the emitter between the polarization and the $\gtwo$ measurements reduces the signal fraction during the latter and raises $\gtwo(0)$ above the prediction, and, in the limit of a steady background, the adjacent-peak ratio overestimates the bright-state $\gtwo(0)$ of strongly blinking emitters. Moreover, the bound of $\leq 0.02$ on the background polarization was obtained at 745--775~nm; close to the ZPL, the background may be weakly polarized (for E7, the emission 2--8~nm from the ZPL shows a visibility of 0.06--0.21 along the ZPL axis), which increases $V_{\mathrm{em}}$ and therefore also raises the measured $\gtwo(0)$ above the prediction. Two emitters with parallel dipoles within the excitation spot would, in turn, combine a high visibility with $\gtwo(0) \geq 0.5$, so that a high visibility alone does not exclude a multi-emitter site. Conversely, a circularly polarized component reduces the linear visibility without affecting the purity, as reported for an hBN emitter with a linear visibility of 0.66 and $\gtwo(0) = 0.035$ \cite{Samaner2025}; the emission visibility is therefore an empirical screening metric: $1-V^{2}$ gives an estimate of $\gtwo(0)$, and the selection threshold is best calibrated with a few HBT measurements for a given fabrication route. These effects scatter the individual values around Equation~\eqref{eq:pred}, but they preserve the ordering of the emitters (Spearman coefficient of 0.81), which is the property a pre-screening step requires. In addition, the polarization series is recorded with the spectrometer that is used to locate the emitters and requires no band-pass filter tuned to each ZPL, and, for a given precision, its acquisition time scales inversely with the count rate, whereas that of a coincidence measurement scales inversely with its square. Moreover, the full series of 91 analyzer angles is not necessary: subsets of eight (four) analyzer settings, corresponding to 24~s (12~s) of exposure and evaluated without the drift correction of the full series, reproduce the visibilities with a median deviation of 0.02 (0.03) and give correlation coefficients with a median of 0.89 (0.88); the threshold classification given below is reproduced in 11 of 12 (15 of 24) subsets (Supporting Information, Section~S1.6); this retrospective analysis indicates that a short measurement retains most of the information. As a practical illustration, a threshold of $V_{\pm5} \geq 0.70$ separates the three emitters with $\gtwo(0) < 0.5$ (E2, E4, and E6, with $\gtwo(0) = 0.40$, 0.40, and 0.47) from the other five; E9, which lies outside the criterion, also reaches $V_{\pm5} = 0.70$ with $\gtwo(0) = 0.18$. Of the 84 emitters, 39 meet the criterion, and the threshold selects eight of them: the three single-photon emitters and five emitters without a recorded HBT measurement, four of which are dimmer than all single-photon emitters (Supporting Information, Section~S6). This threshold was chosen a posteriori and should be validated on an independent set of emitters; moreover, the criterion is conservative, since the filtered measurements of E7 show that an emitter rejected by the threshold can still reach a low $\gtwo(0)$ under different excitation conditions. We also note that the correlation is established for eight emitters prepared by a single fabrication route, and a larger set of emitters, ideally with the polarization and $\gtwo$ measurements recorded at identical pulse energies, will be required to refine the relation and to define a general selection threshold.

\subsection{Photon bunching and pulse-energy dependence of a long-lifetime emitter}
\begin{figure}[!htbp]
\centering
\includegraphics[width=\textwidth]{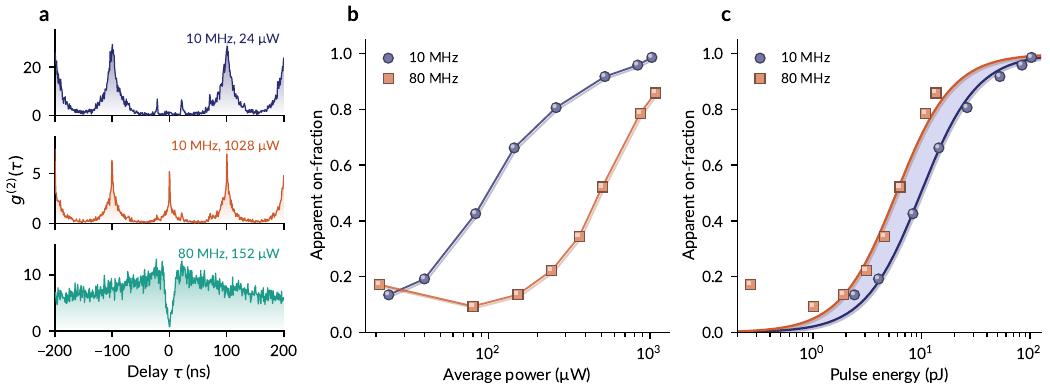}
\caption{(a) Coincidence histograms of E7 at 10~MHz (24 and 1028~$\mu$W) and 80~MHz (152~$\mu$W). Apparent on-fraction $1/g(100~\mathrm{ns})$ versus (b) average power and (c) pulse energy; solid lines: joint fit of all points described in the text; shaded band: residual difference between the repetition rates.}
\label{fig:blink}
\end{figure}

We now turn to E7, which shows the strongest photon bunching among the HBT emitters and whose filtered measurements deviate most from the prediction of Equation~\eqref{eq:pred}. Its photodynamics clarify two choices made in Section~\ref{sec:cohortpol}: the normalization of $\gtwo(0)$ to the adjacent peaks and the selection of the HBT measurements by pulse energy. E7 has a narrow ZPL at 629.5~nm on a broad background and a long PL lifetime of $\approx$12~ns, which results in broad peaks in the coincidence histogram (Figure~\ref{fig:blink}a). Its polarization series was the least stable among the HBT emitters, with fluctuations of the ZPL intensity of 22\% (rms) around the drift-corrected harmonic fit, compared with 2--14\% for the other emitters (Table~S1). The measurement recorded without band-pass filter 9~min after the polarization series gives $\gtwo(0) = 0.68$, close to the prediction of Equation~\eqref{eq:pred} (0.78; Figure~\ref{fig:cohort}c). About 3~h later, the emitter showed a much lower on-state $\gtwo(0)$ of 0.13 with the band-pass filter (10~MHz, 44~$\mu$W). This difference reflects the band-pass filter and a possible change of the emitter in time; since the filtered values remain well below the prediction, the polarization criterion is conservative for this emitter.

E7 exhibits strong photon bunching: at 24~$\mu$W, the areas of the peaks adjacent to zero delay exceed the uncorrelated level by a factor of 7.4 (Figure~\ref{fig:blink}a). The bunching amplitude decreases with increasing power and nearly vanishes at 1028~$\mu$W. In a two-state (on/off) picture, the area of the adjacent peaks normalized to the uncorrelated level at long delays equals the inverse of the fraction of time the emitter spends in the bright state, $f_{\mathrm{on}}$ \cite{Santori2004}. This relation holds if the background is negligible or fluctuates together with the emitter (Section~\ref{sec:theory}) and requires a delay short compared with the blinking relaxation time. Since the bunching partially decays within the first 100~ns at high powers and repetition rates, we use $1/g(100~\mathrm{ns})$ as an apparent on-fraction, which overestimates $f_{\mathrm{on}}$ when the bunching decays within 100~ns. The apparent on-fraction increases from 0.13 at 24~$\mu$W to 0.99 at 1028~$\mu$W (Figure~\ref{fig:blink}b), which suggests that the excitation light itself depopulates the dark state of E7. Such optically induced deshelving and photoinduced blinking have been observed for hBN emitters and other solid-state quantum emitters~\cite{Boll2020,Patel2022,Berhane2017}. This behavior has an important consequence for the normalization of $\gtwo(\tau)$: at 24~$\mu$W, the zero-delay area normalized to the uncorrelated level is 0.97, whereas the on-state value normalized to the adjacent peaks is 0.13. Therefore, for blinking emitters the normalization convention must be specified when $\gtwo(0)$ values are reported and compared.

To identify which excitation parameter sets the on-fraction, the measurements at 10~MHz and 80~MHz are compared. As shown in Figure~\ref{fig:blink}b, the on-fraction curves at the two repetition rates are separated by a factor of about 5 in average power. When plotted as a function of the pulse energy $E = P/f_{\mathrm{rep}}$ (Figure~\ref{fig:blink}c), the two curves approach each other. A joint fit of all 16 points with $f_{\mathrm{on}} = 1/[1 + (E_{50}/sE)^{n}]$, $s = 1$ at 10~MHz and $s = s_{80}$ at 80~MHz, gives $n = 1.7 \pm 0.2$, $E_{50} = 9.8 \pm 0.8$~pJ at 10~MHz, and $s_{80} = 1.7 \pm 0.2$ ($E_{50} = 5.8$~pJ at 80~MHz), and excluding the three highest-power 10-MHz points, where the on-state $\gtwo(0)$ reaches 0.38--0.57, leaves these values unchanged; extrapolating the bunching envelopes to zero delay instead of using the 100-ns peak changes the exponent to $\approx$1.0 but gives a similar scale factor of 2.0--2.2 (Supporting Information, Section~S5). The remaining factor of about 2 corresponds to a weak dependence on the repetition rate, whereas a factor of 8 would be expected if the on-fraction were set by the average power alone. This suggests that the depopulation of the dark state is primarily determined by the incident pulse energy; since the exponent depends on the estimator, it does not by itself identify the number of photons involved in the depopulation. At the same time, the decay time of the bunching shortens from 1.0~$\mu$s at 10~MHz to 0.23~$\mu$s at 80~MHz for the same pulse energy of 4.4~pJ (44~$\mu$W at 10~MHz, 352~$\mu$W at 80~MHz), consistent with a larger number of excitation pulses per unit time. We note that, at 80~MHz, the repetition period of 12.5~ns is comparable to the lifetime of E7, so that the emitter does not fully relax between pulses, and that the two series were recorded about one hour apart. Additional emitters with long lifetimes will be required to establish the generality of this behavior. These observations justify the two choices made in Section~\ref{sec:cohortpol}. First, $\gtwo(0)$ is normalized to the adjacent peaks, since the normalization to long delays would give 0.97 for an emitter whose on-state value is 0.13. Second, measurements recorded at different repetition rates are compared at equal pulse energy, as for E9 (Section~\ref{sec:e9}) and for the measurements selected in Table~\ref{tab:emitters}.

\section{Conclusion}
\label{sec:conclusion}
In conclusion, we investigated the polarization properties and the photon statistics of room-temperature emitters in drop-cast hBN flakes. The ZPL emission of the emitters is strongly polarized, whereas the excitation polarization measured in our setup is weak and uncorrelated with the emission polarization. For a bright emitter, the power dependence of $\gtwo(0)$ and the count rate is quantitatively described by a saturable dipole superimposed on a sub-linear uncorrelated background, and the signal fraction obtained from the photon statistics is consistent with the measured emission visibility. For emitters with a highly polarized ZPL, which can be identified from the same measurement, the emission visibility around the ZPL is correlated with the measured $\gtwo(0)$ with a coefficient of 0.91; for the bright emitter, whose ZPL is only partially polarized, the full relation including the measured dipole visibility reproduces $\gtwo(0)$. Among the 39 emitters with a highly polarized ZPL, a visibility threshold selects the three single-photon emitters together with only five untested ones, and a retrospective subsampling indicates that eight analyzer settings (24~s of exposure) retain this classification. Furthermore, an emitter with a long lifetime shows photon bunching whose apparent on-fraction is primarily determined by the incident pulse energy, which highlights the importance of the normalization convention for blinking emitters. Our results indicate that polarization-resolved spectroscopy, which is routinely performed during emitter characterization, can serve as a fast screening tool to identify high-purity single-photon emitters in drop-cast hBN prior to time-consuming photon-correlation measurements, which is particularly attractive for scalable, low-cost fabrication routes that produce large numbers of candidate emitters.

\section{Experimental Section}
\label{sec:methods}

\subsection{Sample preparation}
Hexagonal boron nitride samples were prepared on Si/SiO$_2$ substrates (oxide thickness $\approx$290~nm) by drop-casting, following a procedure adapted from a previously reported method for producing optically active quantum emitters in hBN nanoflakes \cite{Kretzschmar2024}. A 10~$\mu$L drop of a commercial hBN solution in isopropanol, containing monolayer and few-layer flakes (2D Semiconductors, USA), was deposited onto each substrate and allowed to dry under ambient conditions. The samples were subsequently annealed at 850~$^\circ$C for 10~min under flowing argon. 

\subsection{Optical setup}
Figure~\ref{fig:setup} shows the confocal micro-photoluminescence ($\mu$-PL) setup used to characterize the emission spectra, linear polarization, and second-order photon correlations of individual hBN emitters. The emitters were excited at 532~nm using a picosecond pulsed laser (LDH-P-FA-530XL with PDL 800-D driver, PicoQuant) with a pulse duration below 100~ps and repetition rates of 10~MHz, 20~MHz, and 80~MHz. All excitation powers given in this work are average powers measured before the objective. A half-wave plate (HWP) in the excitation path was used to rotate the linear polarization of the excitation beam. A non-polarizing beam splitter (BS) directed the excitation beam toward the sample, where it was focused and the PL was collected through the same $50\times$ objective (CFI TU Plan Fluor, Nikon) with a numerical aperture of 0.80. The sample was mounted on an XYZ stage; all translation and rotation stages in the setup are motorized. For sample imaging, a flip mirror (FM) in the collection path above the BS directed the light to an imaging branch, in which a white-light source and a camera were combined with a beam splitter, and confocal PL scans were performed over the potential defect sites.

The PL transmitted through the BS passed through a long-pass (LP) filter to suppress the reflected excitation light before being coupled into a multimode fiber (MMF) with a core diameter of 50~$\mu$m. The output of the MMF was connected either to the spectrometer, to a fiber-based 50:50 beam splitter for HBT measurements, or to the lifetime measurement system. PL spectra were recorded with a spectrometer (Shamrock 750, Andor) and a thermoelectrically cooled CCD camera (Newton 920P, Andor) using a 150~grooves/mm grating with a dispersion of 0.229~nm/pixel. The linear polarization of the emission was analyzed using a rotating HWP in front of a fixed polarizing beam splitter (PBS) \cite{Schaefer2007}, such that the polarization state reaching the spectrometer grating remained unchanged during the measurements. The emission HWP and the PBS are mounted on flip mounts and were removed from the collection path for the photon-correlation and lifetime measurements.

The second-order correlation function, $\gtwo(\tau)$, was measured using an HBT interferometer consisting of a fiber beam splitter and two single-photon avalanche diodes (SPCM-AQRH, Excelitas) with dark count rates below 70~counts/s for all but one measurement (Table~S3). To suppress the non-ZPL emission (phonon sidebands and broad background), a band-pass filter suited to the ZPL of the respective emitter, with a nominal FWHM of approximately 10~nm, was placed in front of each detector and angle-tuned to the ZPL; as an example for E9, the transmitted window of the tilted filter centered at 620~nm was measured as 614.9--621.0~nm (Figure~S7). One measurement of E7, used in Figure~\ref{fig:cohort}c, was recorded with the long-pass filter only, before the band-pass filter was tuned to its ZPL. The detection events were recorded with a time tagger (Quark Optical, QO-TDCC8) with 1~ps resolution, and the raw time tags were stored for the offline analysis. The timing jitter of the detectors ($\approx$350~ps each) and of the time tagger ($\approx$20~ps) results in an instrument response of $\approx$0.5~ns (FWHM) for the coincidence histograms and $\approx$0.37~ns for the lifetime histograms, including the laser pulse. Since the peak areas are integrated over $\pm T/2$ and the decay constants are fitted at delays of at least 0.5~ns (lifetime histograms) and 2~ns (coincidence peaks) from the maximum, the instrument response changes the extracted areas, lifetimes, and leakage corrections by less than 0.5\%. For the lifetime measurements, the MMF output was connected to a separate fiber input focused onto a single SPAD, and the synchronization output of the pulsed laser was recorded as the start signal.

\subsection{Polarization analysis}
Excitation (emission) polarization series were recorded by rotating the excitation (emission) HWP from 0$^\circ$ to 180$^\circ$ in steps of 2$^\circ$, with an exposure time of 3~s per spectrum, a repetition rate of 80~MHz, and an average excitation power between 15 and 406~$\mu$W (median 291~$\mu$W; 276--336~$\mu$W for the HBT emitters except E1, 172~$\mu$W). The model of Equation~\eqref{eq:pol} was fitted to each wavelength pixel. Since the PL intensity of most emitters changed during a series, all series were corrected for a linear intensity drift before the analysis (Supporting Information, Section~S1.5). The instrumental contribution to the visibility was verified using the featureless background emission between 745~nm and 775~nm, for which an emission visibility of $\leq 0.02$ was obtained for most emitters, whereas the Si Raman line showed a visibility of 0.73--0.82. The polarization data of all HBT emitters, the drift correction, and the validity ranges of the analysis are given in Supporting Information, Section~S1.

\subsection{Photon correlation analysis}
\label{sec:methods_g2}
For each measurement, coincidences between the two detection channels were histogrammed from the raw time tags over delays up to 2~ms. Under pulsed excitation, uncorrelated light distributes $N_1 N_2 T/T_{\mathrm{acq}}$ coincidences into each peak of the histogram, where $N_{1,2}$ are the numbers of detection events, $T$ is the repetition period, and $T_{\mathrm{acq}}$ is the acquisition time. The normalized area of the $k$-th peak is therefore
\begin{equation}
g_k = \frac{C_k\,T_{\mathrm{acq}}}{N_1 N_2\,T},
\label{eq:gk}
\end{equation}
where $C_k$ is the number of coincidences within the window $|\tau - kT| < T/2$. For emitters with long PL lifetimes $\tau_{\mathrm{r}}$, the contribution of the neighboring peaks to the zero-delay window was corrected with the leakage factor $\exp(-T/2\tau_{\mathrm{r}})$. The repetition period was confirmed from the time-tag data as $T = 100000.09$~ps at 10~MHz, equal to eight periods of the 80~MHz master clock. No background correction was applied. The correlation algorithm was cross-checked against an independent implementation, which reproduced all peak areas to four decimal places.

\subsection{Use of AI tools}
The large language model Claude (Anthropic) was used to assist with the language editing and the improvement of the text of the manuscript and the Supporting Information, with checking the data analysis and the analysis tools, and with statistical consistency checks. No experimental data were generated by the tool. All text, code, and results were reviewed and verified by the author, who takes full responsibility for the content of the manuscript and the Supporting Information.

\section*{Supporting Information}
The Supporting Information is appended after the references.

\section*{Acknowledgements}
This work was supported by the Hacettepe University BAP program (project no. FKB-2025-22226).

\section*{Conflict of Interest}
The author declares no conflict of interest.

\section*{Data Availability Statement}
The data and analysis code that support the findings of this study are available from the corresponding author upon reasonable request.

\bibliographystyle{wileyadv}
\bibliography{hbn_refs}

@article{Aharonovich2016,
  author = {Aharonovich, Igor and Englund, Dirk and Toth, Milos},
  title = {Solid-state single-photon emitters},
  journal = {Nat. Photonics}, volume = {10}, pages = {631--641}, year = {2016}, doi = {10.1038/nphoton.2016.186}}

@article{Tran2016,
  author = {Tran, Toan Trong and Bray, Kerem and Ford, Michael J. and Toth, Milos and Aharonovich, Igor},
  title = {Quantum emission from hexagonal boron nitride monolayers},
  journal = {Nat. Nanotechnol.}, volume = {11}, pages = {37--41}, year = {2016}, doi = {10.1038/nnano.2015.242}}

@article{Martinez2016,
  author = {Mart{\'i}nez, L. J. and Pelini, T. and Waselowski, V. and Maze, J. R. and Gil, B. and Cassabois, G. and Jacques, V.},
  title = {Efficient single photon emission from a high-purity hexagonal boron nitride crystal},
  journal = {Phys. Rev. B}, volume = {94}, pages = {121405}, year = {2016}, doi = {10.1103/PhysRevB.94.121405}}

@article{Kianinia2017,
  author = {Kianinia, Mehran and Tawfik, Sherif Abdulkader and Regan, Blake and Tran, Toan Trong and Ford, Michael J. and Aharonovich, Igor and Toth, Milos},
  title = {Robust solid-state quantum system operating at 800 {K}},
  journal = {ACS Photonics}, volume = {4}, pages = {768--773}, year = {2017}, doi = {10.1021/acsphotonics.7b00086}}

@article{Grosso2017,
  author = {Grosso, Gabriele and Moon, Hyowon and Lienhard, Benjamin and Ali, Sajid and Efetov, Dmitri K. and Furchi, Marco M. and Jarillo-Herrero, Pablo and Ford, Michael J. and Aharonovich, Igor and Englund, Dirk},
  title = {Tunable and high-purity room temperature single-photon emission from atomic defects in hexagonal boron nitride},
  journal = {Nat. Commun.}, volume = {8}, pages = {705}, year = {2017}, doi = {10.1038/s41467-017-00810-2}}

@article{Exarhos2017,
  author = {Exarhos, Annemarie L. and Hopper, David A. and Grote, Richard R. and Alkauskas, Audrius and Bassett, Lee C.},
  title = {Optical signatures of quantum emitters in suspended hexagonal boron nitride},
  journal = {ACS Nano}, volume = {11}, pages = {3328--3336}, year = {2017}, doi = {10.1021/acsnano.7b00665}}

@article{Jungwirth2017,
  author = {Jungwirth, Nicholas R. and Fuchs, Gregory D.},
  title = {Optical absorption and emission mechanisms of single defects in hexagonal boron nitride},
  journal = {Phys. Rev. Lett.}, volume = {119}, pages = {057401}, year = {2017}, doi = {10.1103/PhysRevLett.119.057401}}

@article{Sontheimer2017,
  author = {Sontheimer, Bernd and Braun, Merle and Nikolay, Niko and Sadzak, Nikola and Aharonovich, Igor and Benson, Oliver},
  title = {Photodynamics of quantum emitters in hexagonal boron nitride revealed by low-temperature spectroscopy},
  journal = {Phys. Rev. B}, volume = {96}, pages = {121202}, year = {2017}, doi = {10.1103/PhysRevB.96.121202}}

@article{Boll2020,
  author = {Boll, Mads K. and Radko, Ilya P. and Huck, Alexander and Andersen, Ulrik L.},
  title = {Photophysics of quantum emitters in hexagonal boron-nitride nano-flakes},
  journal = {Opt. Express}, volume = {28}, pages = {7475--7487}, year = {2020}, doi = {10.1364/OE.386629}}

@article{Patel2022,
  author = {Patel, Raj N. and Hopper, David A. and Gusdorff, Jordan A. and Turiansky, Mark E. and Huang, Tzu-Yung and Fishman, Rebecca E. K. and Porat, Benjamin and Van de Walle, Chris G. and Bassett, Lee C.},
  title = {Probing the optical dynamics of quantum emitters in hexagonal boron nitride},
  journal = {PRX Quantum}, volume = {3}, pages = {030331}, year = {2022}, doi = {10.1103/PRXQuantum.3.030331}}

@article{Kumar2024,
  author = {Kumar, Anand and Samaner, {\c{C}}a{\u{g}}lar and Cholsuk, Chanaprom and Matthes, Tjorben and Pa{\c{c}}al, Serkan and Oyun, Yağız and Zand, Ashkan and Chapman, Robert J. and Saerens, Gr{\'e}goire and Grange, Rachel and Suwanna, Sujin and Ate{\c{s}}, Serkan and Vogl, Tobias},
  title = {Polarization dynamics of solid-state quantum emitters},
  journal = {ACS Nano}, volume = {18}, pages = {5270--5281}, year = {2024}, doi = {10.1021/acsnano.3c08940}}

@article{Kretzschmar2024,
  author = {Kretzschmar, Tobias and Ritter, Sebastian and Kumar, Anand and Vogl, Tobias and Eilenberger, Falk and Schmidt, Florian},
  title = {Quantitative investigation of quantum emitter yield in drop-casted hexagonal boron nitride nanoflakes},
  journal = {ACS Appl. Opt. Mater.}, volume = {2}, pages = {1427--1435}, year = {2024}, doi = {10.1021/acsaom.4c00200}}

@article{Brouri2000,
  author = {Brouri, Rosa and Beveratos, Alexios and Poizat, Jean-Philippe and Grangier, Philippe},
  title = {Photon antibunching in the fluorescence of individual color centers in diamond},
  journal = {Opt. Lett.}, volume = {25}, pages = {1294--1296}, year = {2000}, doi = {10.1364/OL.25.001294}}

@article{Samaner2022,
  author = {Samaner, {\c{C}}a{\u{g}}lar and Pa{\c{c}}al, Serkan and Mutlu, G{\"o}rkem and Uyan{\i}k, K{\i}van{\c{c}} and Ate{\c{s}}, Serkan},
  title = {Free-space quantum key distribution with single photons from defects in hexagonal boron nitride},
  journal = {Adv. Quantum Technol.}, volume = {5}, pages = {2200059}, year = {2022}, doi = {10.1002/qute.202200059}}

@article{AlJuboori2023,
  author = {Al-Juboori, Ali and Zeng, Helen Zhi Jie and Nguyen, Minh Anh Phan and Ai, Xiaoyu and Laucht, Arne and Solntsev, Alexander and Toth, Milos and Malaney, Robert and Aharonovich, Igor},
  title = {Quantum key distribution using a quantum emitter in hexagonal boron nitride},
  journal = {Adv. Quantum Technol.}, volume = {6}, pages = {2300038}, year = {2023}, doi = {10.1002/qute.202300038}}

@article{Ari2025,
  author = {Ar{\i}, Ozan and Polat, Nahit and F{\i}rat, Volkan and {\c{C}}ak{\i}r, {\"O}zg{\"u}r and Ate{\c{s}}, Serkan},
  title = {Temperature-dependent spectral properties of hexagonal boron nitride color centers},
  journal = {ACS Photonics}, volume = {12}, pages = {1676--1682}, year = {2025}, doi = {10.1021/acsphotonics.4c02616}}

@article{Jones2023,
  author = {Jones, Callum and Xavier, Jolly and Vartabi Kashanian, Samir and Nguyen, Minh and Aharonovich, Igor and Vollmer, Frank},
  title = {Time-dependent {Mandel} {Q} parameter analysis for a hexagonal boron nitride single photon source},
  journal = {Opt. Express}, volume = {31}, number = {6}, pages = {10794--10804}, year = {2023}, doi = {10.1364/OE.485216}}

@article{Zhong2024,
  author = {Zhong, Ding and Gao, Shiyuan and Saccone, Max and Greer, Julia R. and Bernardi, Marco and Nadj-Perge, Stevan and Faraon, Andrei},
  title = {Carbon-related quantum emitter in hexagonal boron nitride with homogeneous energy and 3-fold polarization},
  journal = {Nano Lett.}, volume = {24}, number = {4}, pages = {1106--1113}, year = {2024}, doi = {10.1021/acs.nanolett.3c03628}}

@article{Li2023,
  author = {Li, Sylvia Xin and Ichihara, Takeo and Park, Hyoju and He, Guangwei and Kozawa, Daichi and Wen, Yi and Koman, Volodymyr B. and Zeng, Yuwen and Kuehne, Matthias and Yuan, Zhe and Faucher, Samuel and Warner, Jamie H. and others},
  title = {Prolonged photostability in hexagonal boron nitride quantum emitters},
  journal = {Commun. Mater.}, volume = {4}, pages = {19}, year = {2023}, doi = {10.1038/s43246-023-00345-8}}

@article{Mai2025,
  author = {Mai, Thi Ngoc Anh and Hossain, Md Shakhawath and Nguyen, Nhat Minh and Chen, Yongliang and Chen, Chaohao and Xu, Xiaoxue and Trinh, Quang Thang and Dinh, Toan and Tran, Toan Trong},
  title = {Quantum emitters in hexagonal boron nitride: principles, engineering and applications},
  journal = {Adv. Funct. Mater.}, volume = {36}, number = {20}, pages = {2500714}, year = {2026}, doi = {10.1002/adfm.202500714}}

@article{MartinezPons2026,
  author = {Vidal Mart{\'i}nez-Pons, J. and Kim, S. K. and Behrens, M. and Izquierdo-Molina, A. and Menendez Rua, A. and Pa{\c{c}}al, S. and Ate{\c{s}}, S. and Vi{\~n}a, L. and Ant{\'o}n-Solanas, C.},
  title = {Temporal coherence of single photons emitted by hexagonal boron nitride defects at room temperature},
  journal = {ACS Photonics}, volume = {13}, number = {1}, pages = {282--289}, year = {2026}, doi = {10.1021/acsphotonics.5c02227}}

@article{Berhane2017,
  author = {Berhane, Amanuel M. and Bradac, Carlo and Aharonovich, Igor},
  title = {Photoinduced blinking in a solid-state quantum system},
  journal = {Phys. Rev. B}, volume = {96}, pages = {041203}, year = {2017}, doi = {10.1103/PhysRevB.96.041203}}

@misc{Pacal2026,
  author  = {Pa{\c{c}}al, Serkan and Cholsuk, Chanaprom and Hazra, Mouli and Samaner, {\c{C}}a{\u{g}}lar and {\c{C}}ak{\i}r, {\"O}zg{\"u}r and Vogl, Tobias and Ate{\c{s}}, Serkan},
  title   = {Transition dipole rotation beyond the {Condon} approximation in single h{BN} quantum emitters},
  howpublished = {arXiv:2604.07314},
  year    = {2026}}

@article{Bommer2019,
  author = {Bommer, Alexander and Becher, Christoph}, title = {New insights into nonclassical light emission from defects in multi-layer hexagonal boron nitride},
  journal = {Nanophotonics}, volume = {8}, number = {11}, pages = {2041--2048}, year = {2019}, doi = {10.1515/nanoph-2019-0123}}

@article{Fournier2023,
  author = {Fournier, Cl{\'e}ment and Roux, S{\'e}bastien and Watanabe, Kenji and Taniguchi, Takashi and Buil, St{\'e}phanie and Barjon, Julien and Hermier, Jean-Pierre and Delteil, Aymeric},
  title = {Two-photon interference from a quantum emitter in hexagonal boron nitride}, journal = {Phys. Rev. Appl.}, volume = {19}, number = {4}, pages = {L041003}, year = {2023}, doi = {10.1103/PhysRevApplied.19.L041003}}

@article{Gerard2026,
  author = {G{\'e}rard, Domitille and Buil, St{\'e}phanie and Watanabe, Kenji and Taniguchi, Takashi and Hermier, Jean-Pierre and Delteil, Aymeric},
  title = {Resonance fluorescence and indistinguishable photons from a coherently driven {B} centre in h{BN}}, journal = {Nat. Commun.}, volume = {17}, number = {1}, pages = {1843}, year = {2026}, doi = {10.1038/s41467-026-68555-5}}

@article{Samaner2025,
  author = {Samaner, {\c{C}}a{\u{g}}lar and Ate{\c{s}}, Serkan}, title = {Time-resolved {Stokes} polarization analysis of single photon emitters in hexagonal boron nitride},
  journal = {ACS Photonics}, volume = {12}, number = {9}, pages = {5042--5049}, year = {2025}, doi = {10.1021/acsphotonics.5c00988}}

@article{Schaefer2007,
  author = {Schaefer, Beth and Collett, Edward and Smyth, Robert and Barrett, Daniel and Fraher, Beth}, title = {Measuring the {Stokes} polarization parameters},
  journal = {Am. J. Phys.}, volume = {75}, number = {2}, pages = {163--168}, year = {2007}, doi = {10.1119/1.2386162}}

@article{Wigger2019,
  author = {Wigger, Daniel and Schmidt, Robert and Del Pozo-Zamudio, Osvaldo and Preu{\ss}, Johann A. and Tonndorf, Philipp and Schneider, Robert and Steeger, Pierre and Kern, Johannes and Khodaei, Yashar and Sperling, Jaroslaw and Michaelis de Vasconcellos, Steffen and Bratschitsch, Rudolf and Kuhn, Tilmann},
  title = {Phonon-assisted emission and absorption of individual color centers in hexagonal boron nitride}, journal = {2D Mater.}, volume = {6}, number = {3}, pages = {035006}, year = {2019}, doi = {10.1088/2053-1583/ab1188}}

@article{Eisaman2011,
  author = {Eisaman, M. D. and Fan, J. and Migdall, A. and Polyakov, S. V.}, title = {Invited review article: Single-photon sources and detectors},
  journal = {Rev. Sci. Instrum.}, volume = {82}, number = {7}, pages = {071101}, year = {2011}, doi = {10.1063/1.3610677}}

@article{Caldwell2019,
  author = {Caldwell, Joshua D. and Aharonovich, Igor and Cassabois, Guillaume and Edgar, James H. and Gil, Bernard and Basov, D. N.}, title = {Photonics with hexagonal boron nitride},
  journal = {Nat. Rev. Mater.}, volume = {4}, number = {8}, pages = {552--567}, year = {2019}, doi = {10.1038/s41578-019-0124-1}}

@article{Montblanch2023,
  author = {Montblanch, Alejandro R.-P. and Barbone, Matteo and Aharonovich, Igor and Atat{\"u}re, Mete and Ferrari, Andrea C.}, title = {Layered materials as a platform for quantum technologies},
  journal = {Nat. Nanotechnol.}, volume = {18}, number = {6}, pages = {555--571}, year = {2023}, doi = {10.1038/s41565-023-01354-x}}

@article{Vuong2016,
  author = {Vuong, T. Q. P. and Cassabois, G. and Valvin, P. and Ouerghi, A. and Chassagneux, Y. and Voisin, C. and Gil, B.}, title = {Phonon-photon mapping in a color center in hexagonal boron nitride},
  journal = {Phys. Rev. Lett.}, volume = {117}, number = {9}, pages = {097402}, year = {2016}, doi = {10.1103/PhysRevLett.117.097402}}

@article{Feldman2019,
  author = {Feldman, Matthew A. and Puretzky, Alex and Lindsay, Lucas and Tucker, Ethan and Briggs, Dayrl P. and Evans, Philip G. and Haglund, Richard F. and Lawrie, Benjamin J.}, title = {Phonon-induced multicolor correlations in h{BN} single-photon emitters},
  journal = {Phys. Rev. B}, volume = {99}, number = {2}, pages = {020101}, year = {2019}, doi = {10.1103/PhysRevB.99.020101}}

@article{Sajid2020,
  author = {Sajid, A. and Ford, Michael J. and Reimers, Jeffrey R.}, title = {Single-photon emitters in hexagonal boron nitride: a review of progress},
  journal = {Rep. Prog. Phys.}, volume = {83}, number = {4}, pages = {044501}, year = {2020}, doi = {10.1088/1361-6633/ab6310}}

@article{Santori2004,
  author = {Santori, Charles and Fattal, David and Vu{\v{c}}kovi{\'c}, Jelena and Solomon, Glenn S. and Waks, Edo and Yamamoto, Yoshihisa}, title = {Submicrosecond correlations in photoluminescence from {InAs} quantum dots},
  journal = {Phys. Rev. B}, volume = {69}, number = {20}, pages = {205324}, year = {2004}, doi = {10.1103/PhysRevB.69.205324}}

@article{Fischer2017,
  author = {Fischer, Kevin A. and Hanschke, Lukas and Wierzbowski, Jakob and Simmet, Tobias and Dory, Constantin and Finley, Jonathan J. and Vu{\v{c}}kovi{\'c}, Jelena and M{\"u}ller, Kai}, title = {Signatures of two-photon pulses from a quantum two-level system},
  journal = {Nat. Phys.}, volume = {13}, pages = {649--654}, year = {2017}, doi = {10.1038/nphys4052}}

@article{Jungwirth2016,
  author = {Jungwirth, Nicholas R. and Chang, Hung-Shen and Jiang, Mingde and Fuchs, Gregory D.},
  title = {Polarization spectroscopy of defect-based single photon sources in {ZnO}},
  journal = {ACS Nano}, volume = {10}, pages = {1210--1215}, year = {2016}, doi = {10.1021/acsnano.5b06515}}

@article{Ishii2018,
  author = {Ishii, Akihiro and He, Xiaowei and Hartmann, Nicolai F. and Machiya, Hidenori and Htoon, Han and Doorn, Stephen K. and Kato, Yuichiro K.},
  title = {Enhanced single-photon emission from carbon-nanotube dopant states coupled to silicon microcavities},
  journal = {Nano Lett.}, volume = {18}, pages = {3873--3878}, year = {2018}, doi = {10.1021/acs.nanolett.8b01170}}

@article{Temple1973,
  author = {Temple, P. A. and Hathaway, C. E.},
  title = {Multiphonon {Raman} spectrum of silicon},
  journal = {Phys. Rev. B}, volume = {7}, pages = {3685--3697}, year = {1973}, doi = {10.1103/PhysRevB.7.3685}}

@article{Reich2005,
  author = {Reich, Stephanie and Ferrari, A. C. and Arenal, R. and Loiseau, A. and Bello, I. and Robertson, J.},
  title = {Resonant {Raman} scattering in cubic and hexagonal boron nitride},
  journal = {Phys. Rev. B}, volume = {71}, pages = {205201}, year = {2005}, doi = {10.1103/PhysRevB.71.205201}}

@article{Kudyshev2020,
  author = {Kudyshev, Zhaxylyk A. and Bogdanov, Simeon I. and Isacsson, Theodor and Kildishev, Alexander V. and Boltasseva, Alexandra and Shalaev, Vladimir M.},
  title = {Rapid Classification of Quantum Sources Enabled by Machine Learning},
  journal = {Adv. Quantum Technol.},
  year = {2020},
  volume = {3},
  number = {10},
  pages = {2000067},
  doi = {10.1002/qute.202000067}
}



\section*{Supplementary material}

# Supporting Information

## Emission Polarization as a Rapid Screening Tool for the Single-Photon Purity of Room-Temperature Emitters in Drop-Cast Hexagonal Boron Nitride


Ozan Arı

Institute of Nuclear Sciences, Hacettepe University, 06800 Ankara, Türkiye

E-mail: ozanari@hacettepe.edu.tr


**Number of pages:** 15  **Figures:** S1–S12  **Tables:** S1–S7

## Contents



All wavelengths were corrected by $-1.86$ nm using the first-order Raman lines of Si ($520.7\,\mathrm{cm}^{-1}$) and hBN ($1366\,\mathrm{cm}^{-1}$) present in every spectrum.

## S1 Polarization analysis

**Harmonic decomposition.** For each pixel, the 91 spectra of a series (HWP angle $\theta = 0$–$180^\circ$ in $2^\circ$ steps, 3 s exposure, 15–406 µW, median 291 µW) were fitted by linear least squares with $I(\theta) = a + b\cos 4\theta + c\sin 4\theta$, which gives the mean $a$, the modulation $M = \sqrt{b^2 + c^2}$, the visibility $V = M/a$, and the dipole orientation $\varphi = \frac{1}{2}\,\mathrm{atan2}(c, b)$ (modulo $180^\circ$), expressed as a polarization angle (twice the HWP angle). Window visibilities ($\pm 1.5$, $\pm 3$, $\pm 5$, $\pm 10$ nm, full spectrum) are the visibilities of the window-integrated intensity, $|\sum (b + ic)|/\sum a = |\sum M e^{2i\varphi}|/\sum a$. Unless stated otherwise, all values are drift-corrected. The line-only visibility subtracts from the maximum $(a + M)$ and minimum $(a - M)$ spectra a constant baseline averaged over 4–8 nm on both sides of the ZPL and integrates the remainder over $\pm 1.5$ nm. The axis of a window is half the phase of $\sum M e^{2i\varphi}$, modulo $180^\circ$.

**Drift correction.** The ZPL signal ($\pm 1.5$ nm) of each series was fitted with $I = [1 + d\,(t - \frac{1}{2})]\,(a + b\cos 4\theta + c\sin 4\theta)$, $t$ being the normalized acquisition time; all spectra were divided by $1 + d\,(t - \frac{1}{2})$ (Section S1.5).

**Polar plots.** The ZPL signal (±1.5 nm, unsaturated pixels, drift-corrected, no background subtraction) was fitted with $A + B\cos^2(\phi - \phi_0)$, with $\phi = 2\theta$. For the excitation series of E9 (main manuscript, Figure 2b), the pulsed saturable-dipole model $I = A\{1 - \exp[-X_0(\varepsilon + \cos^2(\phi - \phi_{\text{ex}}))]\}$, consistent with the saturation law of Section S4, was used (bounds $0 \leq X_0 \leq 10^3$, $0 \leq \varepsilon \leq 10$; starting values $X_0 = 0.5$, 2, 5 and $\phi_{\text{ex}} = 0$–3 rad, best solution kept). Result: $X_0 = 1.47 \pm 0.16$, $\varepsilon = 0.31 \pm 0.03$, $\phi_{\text{ex}} = 159.4^\circ$, pulse energy at the absorption maximum $X_0(1 + \varepsilon) = 1.9\,E_{\text{sat}}$, absorption dipole visibility $V_{\text{abs}} = 1/(1 + 2\varepsilon) = 0.62 \pm 0.01$, rms residual 0.034, compared with 0.047 for a $\cos^2$ fit ($V = 0.37$). The emission series of E9 is described by $\cos^2$ with $V = 0.72$ and an rms residual of 0.009.

**Validity.** The harmonic model is valid only for the fourth harmonic of $\theta$; a second harmonic ($\cos 8\theta$) is absent in all emission series ($\leq 1\%$ of the fundamental). In the excitation series, a second harmonic is significant (F-test, $p < 0.01$) in 47 of the 84 emitters, with a median amplitude of 0.17 of the fundamental (16% for E9), consistent with absorption saturation at the powers of the series (main manuscript, Section 2.2). Pixels with raw counts above 55 000 in any spectrum are excluded (only E9, Section S1.4). The line-only visibility requires a flat local background within ±8 nm; ZPLs coinciding with the hBN $\mathrm{E}_{2g}$ Raman line (573.7 nm; two emitters) or the second-order Si band (559–563 nm; one emitter), or lying at the edge of the recorded spectral range (two emitters), were excluded; for retained ZPLs close to these Raman features, masking checks are given in Section S1.7.

Table S1: Polarization parameters of the HBT emitters (drift-corrected). $P$: power of the emission series; $V_{\text{line}}$: line-only visibility; $V_{\pm 1.5}$, $V_{\pm 5}$: window visibilities of the emission; $\varphi_{\text{em}}$, $\varphi_{\text{ex}}$: dipole orientations; $\Delta\phi$: misalignment; $d_{\text{em}}$: intensity drift over the emission series; $\eta_{\text{rot}}$: reduction of $V_{\pm 5}$ by the rotation of the dipole axis within the window (Section S1.2); $\sigma_{\text{res}}$: rms fluctuation of the ZPL signal around the drift-corrected harmonic fit, relative to the mean (Section S1.5).

| | $\lambda_{\text{ZPL}}$ (nm) | $P$ ($\mu$W) | $V_{\text{line}}^{\text{em}}$ | $V_{\text{line}}^{\text{ex}}$ | $V_{\pm 1.5}$ | $V_{\pm 5}$ | $\varphi_{\text{em}}$ ($^\circ$) | $\varphi_{\text{ex}}$ ($^\circ$) | $\Delta\phi$ ($^\circ$) | $d_{\text{em}}$ (%) | $\eta_{\text{rot}}$ | $\sigma_{\text{res}}$ |
|---|---|---|---|---|---|---|---|---|---|---|---|---|
| E1 | 697.9 | 172 | 0.98 | 0.55 | 0.74 | 0.65 | 69 | 36 | 33 | +15 | 1.000 | 0.13 |
| E2 | 563.8 | 303 | 0.93 | 0.52 | 0.90 | 0.88 | 65 | 159 | 87 | −23 | 0.998 | 0.09 |
| E3 | 630.6 | 327 | 0.96 | 0.75 | 0.80 | 0.65 | 159 | 154 | 5 | −1 | 1.000 | 0.03 |
| E4 | 663.6 | 329 | 0.93 | 0.40 | 0.85 | 0.80 | 160 | 173 | 13 | −22 | 0.997 | 0.08 |
| E5 | 605.7 | 297 | 0.87 | 0.14 | 0.74 | 0.67 | 82 | 153 | 70 | −42 | 0.992 | 0.14 |
| E6 | 621.7 | 293 | 0.88 | 0.34 | 0.79 | 0.75 | 19 | 4 | 15 | −7 | 1.000 | 0.03 |
| E7 | 629.5 | 292 | 0.91 | 0.56 | 0.67 | 0.47 | 111 | 149 | 38 | −62 | 0.988 | 0.22 |
| E8 | 597.5 | 283 | 0.87 | 0.44 | 0.60 | 0.52 | 27 | 178 | 29 | −30 | 0.999 | 0.08 |
| E9 | 619.9 | 279 | 0.77 | 0.38 | 0.72 | 0.70 | 65 | 159 | 86 | −24 | 0.998 | 0.02 |
| E10 | 610.3 | 276 | 0.35 | 0.40 | 0.35 | 0.34 | 153 | 69 | 84 | +3 | 0.977 | 0.09 |
| E11 | 564.3 | 336 | 0.45 | 0.28 | 0.41 | 0.39 | 54 | 79 | 25 | −43 | 0.974 | 0.07 |

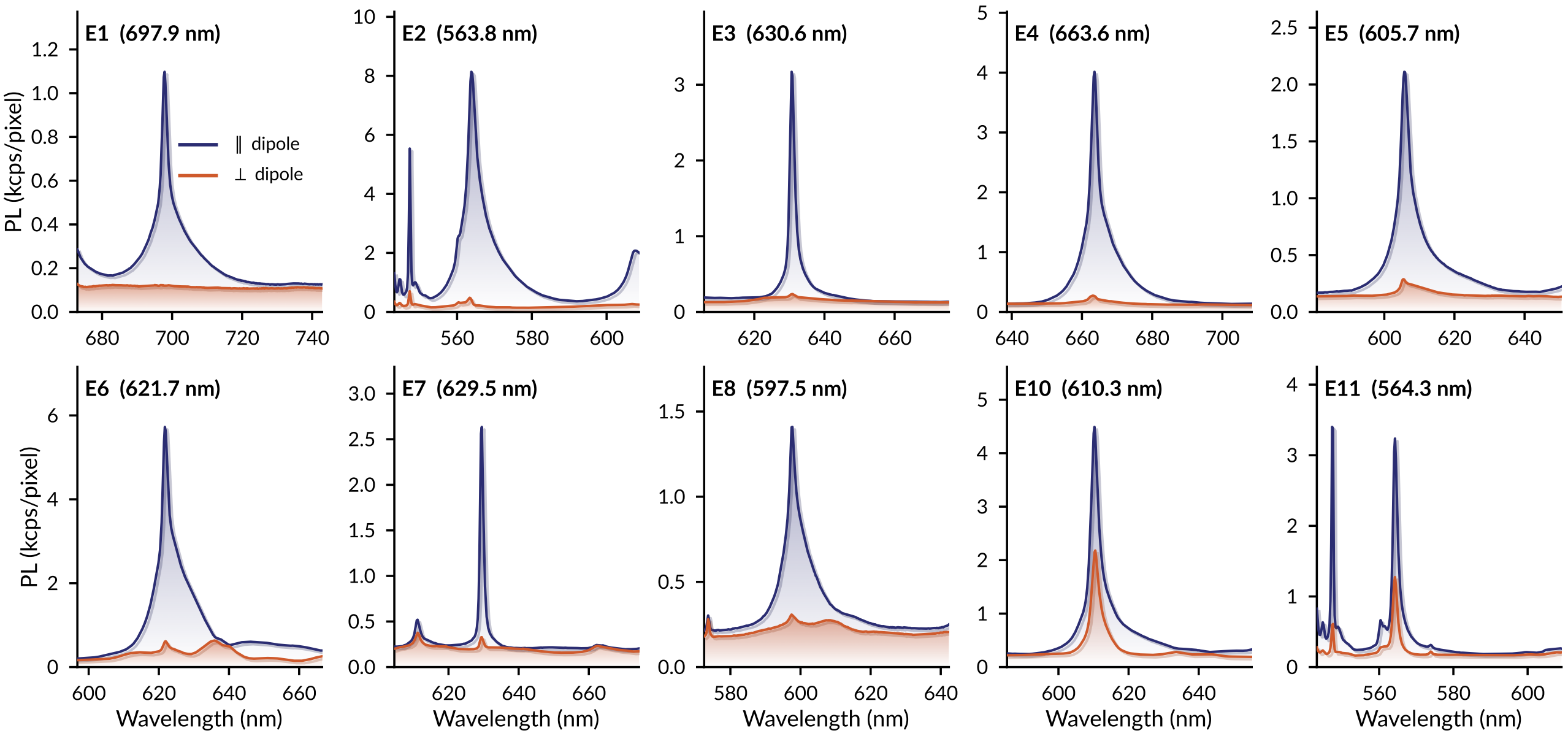


Figure S1: PL spectra of the HBT emitters with the emission analyzer parallel ($a + M$) and perpendicular ($a - M$) to the dipole, ZPL $-25$ to $+45$ nm. E9: main manuscript, Figure 2a.

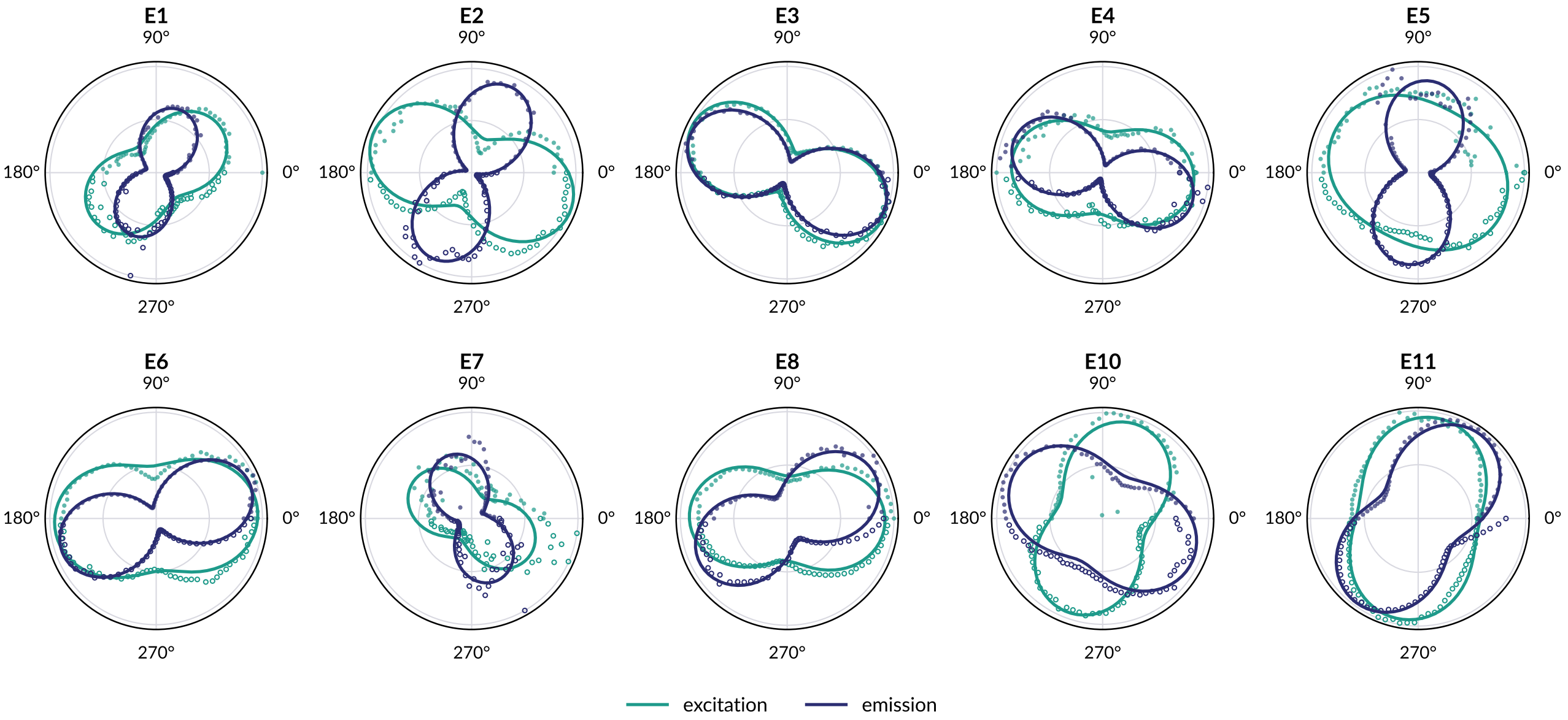


Figure S2: Drift-corrected ZPL intensity ($\pm 1.5$ nm) versus excitation and emission polarization angle with $\cos^2$ fits; filled (open) symbols: first (second) half of the series. E9: main manuscript, Figure 2b.

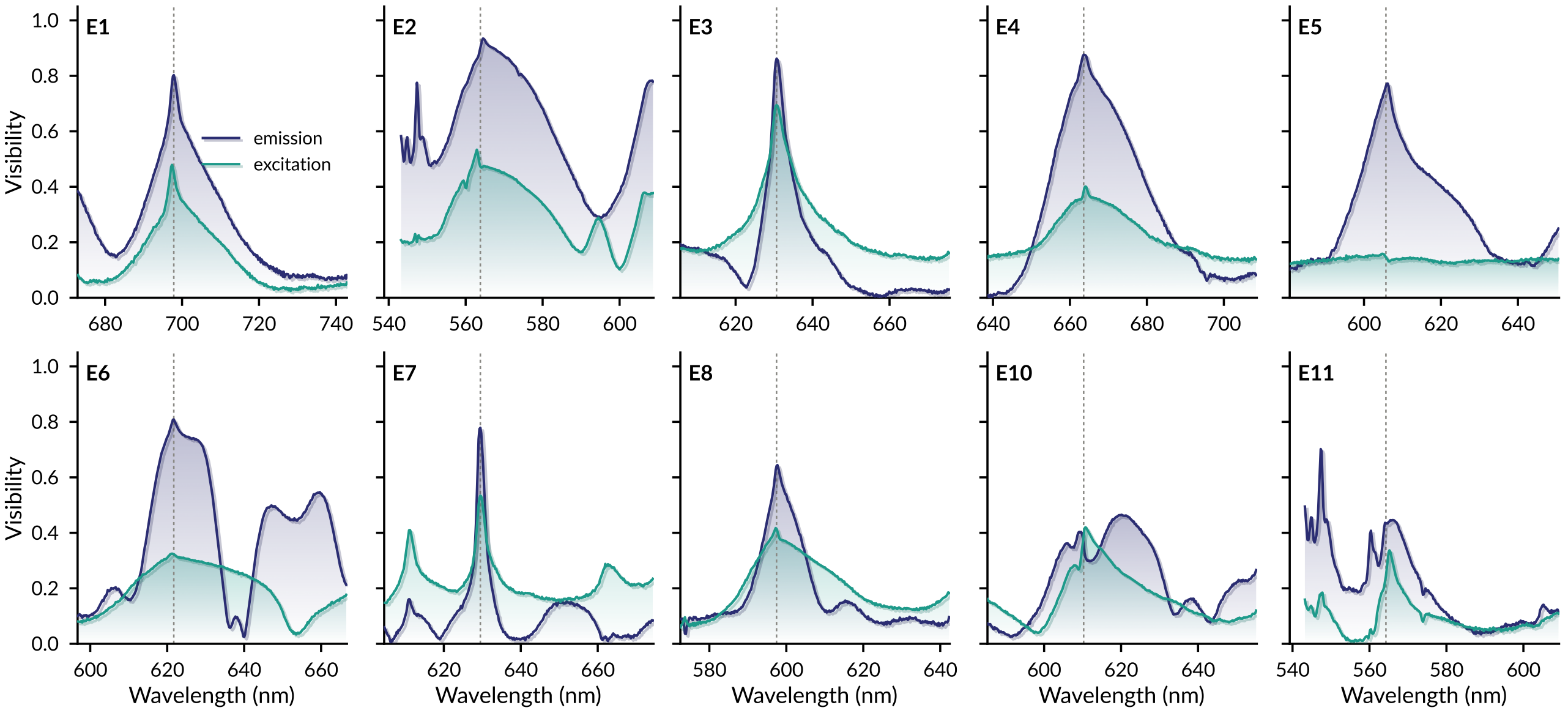


Figure S3: Spectral dependence of the emission and excitation visibility; dotted line: ZPL. E9: main manuscript, Figure 2d.

## S1.1 Optical image of E9

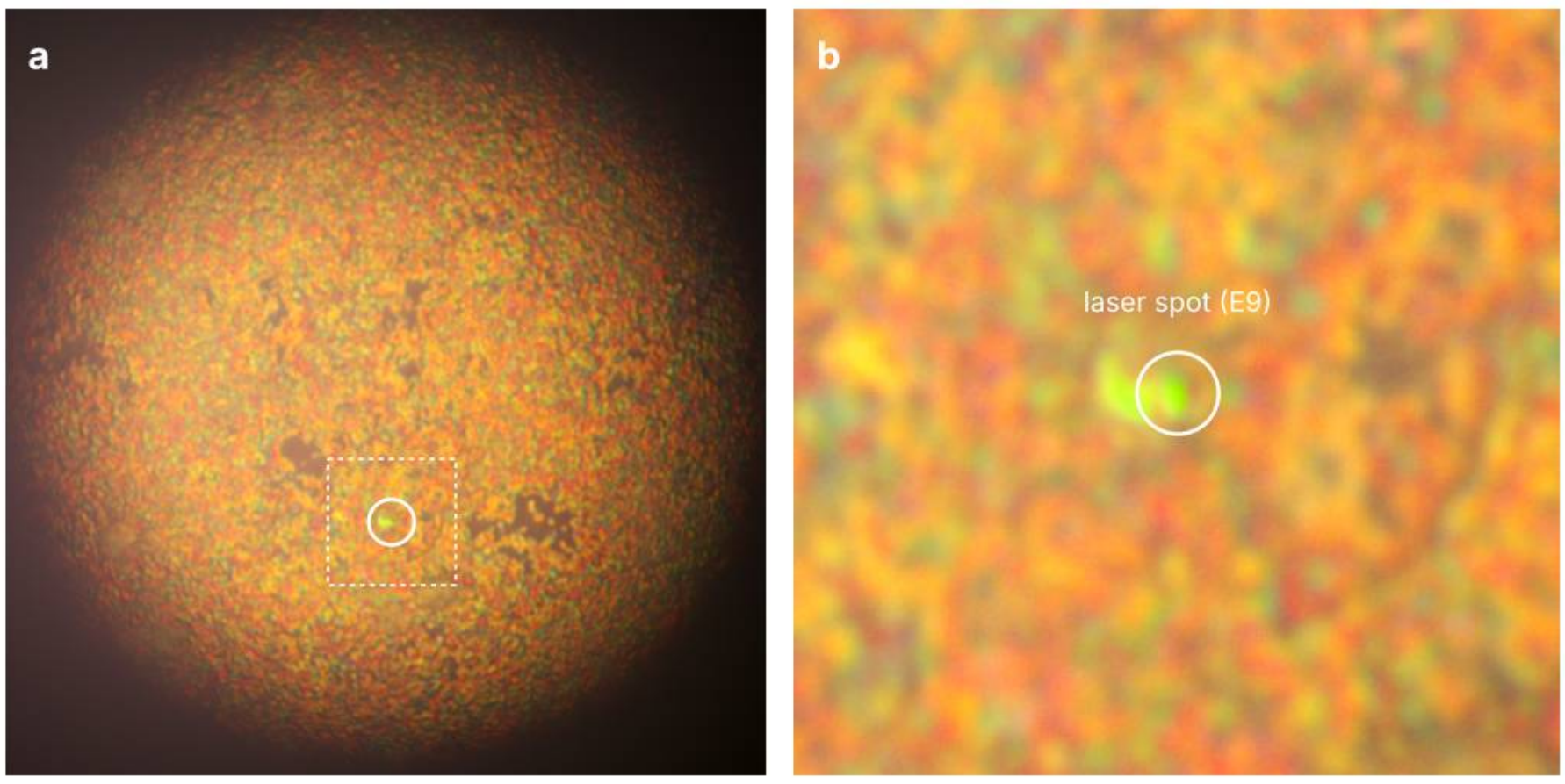


Figure S4: (a) Camera image of the sample region of E9 under white-light illumination through the 50× objective, recorded before the polarization series; circle: excitation laser spot on E9. (b) Enlarged view of the dashed region. Reduced resolution.

## S1.2 Rotation of the dipole axis across the spectrum

The dipole orientation was determined in 4-nm bins from ZPL−10 to ZPL+30 nm. The axis of E9 stays within $5^\circ$ of its ZPL orientation; for the other emitters, the maximum deviation is 7–66$^\circ$, mostly in regions dominated by the background. Within $\pm 5$ nm, the rotation reduces the window visibility by the factor $\eta_{\mathrm{rot}} = |\sum M e^{2i\varphi}| / \sum M \geq 0.974$ (Table S1).

## S1.3 Instrumental contribution

The emission polarization was analyzed with a rotating HWP in front of a fixed PBS, such that the polarization state at the spectrometer grating is constant. The featureless background between 745 nm and 775 nm shows emission visibilities $\leq 0.02$ for most emitters, which bounds the instrumental contribution. The Si Raman line shows an emission visibility of 0.73–0.82 for all emitters, as expected for Raman scattering from crystalline Si. No equivalent calibration is available for the excitation path.

The excitation axes of the 84 emitters cluster around 157° (mean resultant length 0.42, Rayleigh $p = 4 \times 10^{-7}$; 38 emitters between 150° and 180°), whereas the emission axes are uniformly distributed (mean resultant length 0.16, $p = 0.11$). This indicates an instrumental modulation of the excitation power with the excitation polarization; the excitation visibilities, the excitation axes, and the excitation–emission misalignments are therefore treated as indicative only.

## S1.4 Detector saturation

All 84 series were scanned for CCD saturation within ±2.5 nm of the ZPL. Only E9 is affected: the ZPL maximum is flat-topped at ≈57 700 counts (nine pixels in the excitation series; four pixels in 23 of the 91 emission spectra). The saturated pixels were excluded; the line-only visibilities of E9 before drift correction are 0.79 (emission) and 0.33 (excitation), compared with 0.78 and 0.19 when they are included (0.77 and 0.38 after drift correction), and the dipole axes are unchanged.

## S1.5 Intensity drift during the series

Every polarization state is measured twice, in the first and in the second half of a series (HWP angles $\theta$ and $\theta + 90°$). For E9, the ZPL signal decreased by 20% (excitation) and 11% (emission) between these two measurements, i.e., over half a series; the drift over the full series, $d$, amounts to 43% and 24%. The median drift over a series is −13% (interquartile range −42 to −2%) for the excitation and −15% (−41 to −1%) for the emission series of the 84 emitters. The correction leaves the median line-only visibilities unchanged (0.79 and 0.41) and changes individual values by a median of 0.009 (emission) and 0.017 (excitation). Without it, the Spearman coefficient between the two visibilities is 0.08 ($p = 0.46$) instead of 0.00 ($p = 0.97$), and the correlation between $1 - V_{\pm 5}^2$ and $g^{(2)}(0)$ (Section S6) is $r = 0.89$ instead of 0.91. The residual fluctuation $\sigma_{\text{res}}$, the rms deviation of the ZPL signal from the drift-corrected harmonic fit relative to the mean, characterizes the stability of the emitter during the series; it is 0.02–0.14 for the HBT emitters except E7 (0.22; Table S1). For E9, a second harmonic with 16% of the fundamental and a phase that flattens the maxima appears with the same relative amplitude in the ZPL, the phonon sidebands, and the background of the excitation series, but not in the emission series; since the phonon-sideband and background counts are far below the CCD saturation, the distortion originates from the saturation of the absorption.

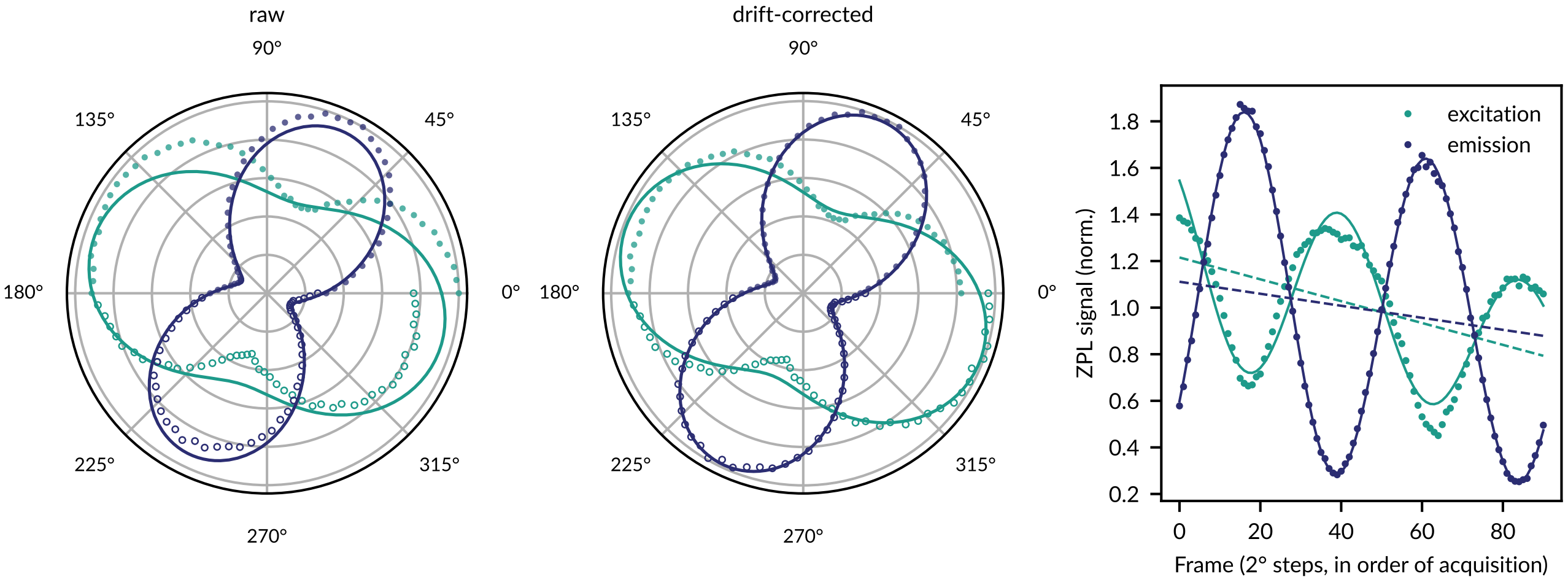


Figure S5: Polarization series of E9 (ZPL ±1.5 nm). Polar plots of the raw (left) and drift-corrected (middle) data with $\cos^2$ fits; filled (open) symbols: first (second) half. (Right) ZPL signal in acquisition order with fits including the drift (solid) and the drift trend (dashed).

## S1.6 Reduced number of analyzer settings

To estimate how many analyzer settings are needed, the emission visibility within ±5 nm was recomputed from subsets of $n$ equally spaced HWP angles (all possible starting angles in either half of the

series; 3 s per angle), using only the raw spectra of the selected angles, that is, without the drift correction derived from the full series. For the eight emitters that meet the visibility criterion (Section S6), the deviation from the drift-corrected full-series value has a median of 0.025 (90th percentile 0.08) for $n = 4$ (12 s) and 0.021 (0.06) for $n = 8$ (24 s). The Pearson coefficient between $1 - V_{\pm 5}^2$ and $g^{(2)}(0)$ has a median of 0.88 (range 0.53–0.94) for $n = 4$ and 0.89 (0.80–0.93) for $n = 8$, compared with 0.91 for the full series. The threshold $V_{\pm 5} \geq 0.70$ reproduces the classification of the full series in 15 of 24 subsets for $n = 4$ and in 11 of 12 for $n = 8$; the deviations arise mainly from E5 and E1 ($V_{\pm 5} = 0.67$ and 0.65), whose intensity fluctuated most during the series ($\sigma_{\mathrm{res}} = 0.14$ and 0.13). With $n = 2$, the three harmonic parameters are underdetermined.

## S1.7 Further checks

(i) The scalar window visibility $\sum M / \sum a$ differs from the vector visibility by at most 0.014 within $\pm 5$ nm. (ii) Excluding the second-order Si Raman band (559–563 nm) from the window of E2 and E11, whose ZPLs are close to it, increases $V_{\pm 5}$ from 0.88 to 0.91 and from 0.39 to 0.42, respectively, so that the polarized Raman scattering does not inflate their visibility. Similarly, masking the hBN Raman line ($\pm 1.5$ nm around 573.7 nm) in the window and in the baseline of the nine retained emitters with a ZPL within 8 nm of it changes $V_{\pm 5}$ by at most 0.023 and does not change the membership of any emitter in the line-only criterion or in the threshold $V_{\pm 5} \geq 0.70$. (iii) Bootstrap resampling of the analyzer angles gives statistical uncertainties of $V_{\pm 5}$ of 0.002–0.02. (iv) The line-only excitation visibility does not correlate with $g^{(2)}(0)$ ($r = -0.45$, $p = 0.26$, for $1 - V_{\mathrm{ex}}^2$, $n = 8$).

## S1.8 ZPL distribution

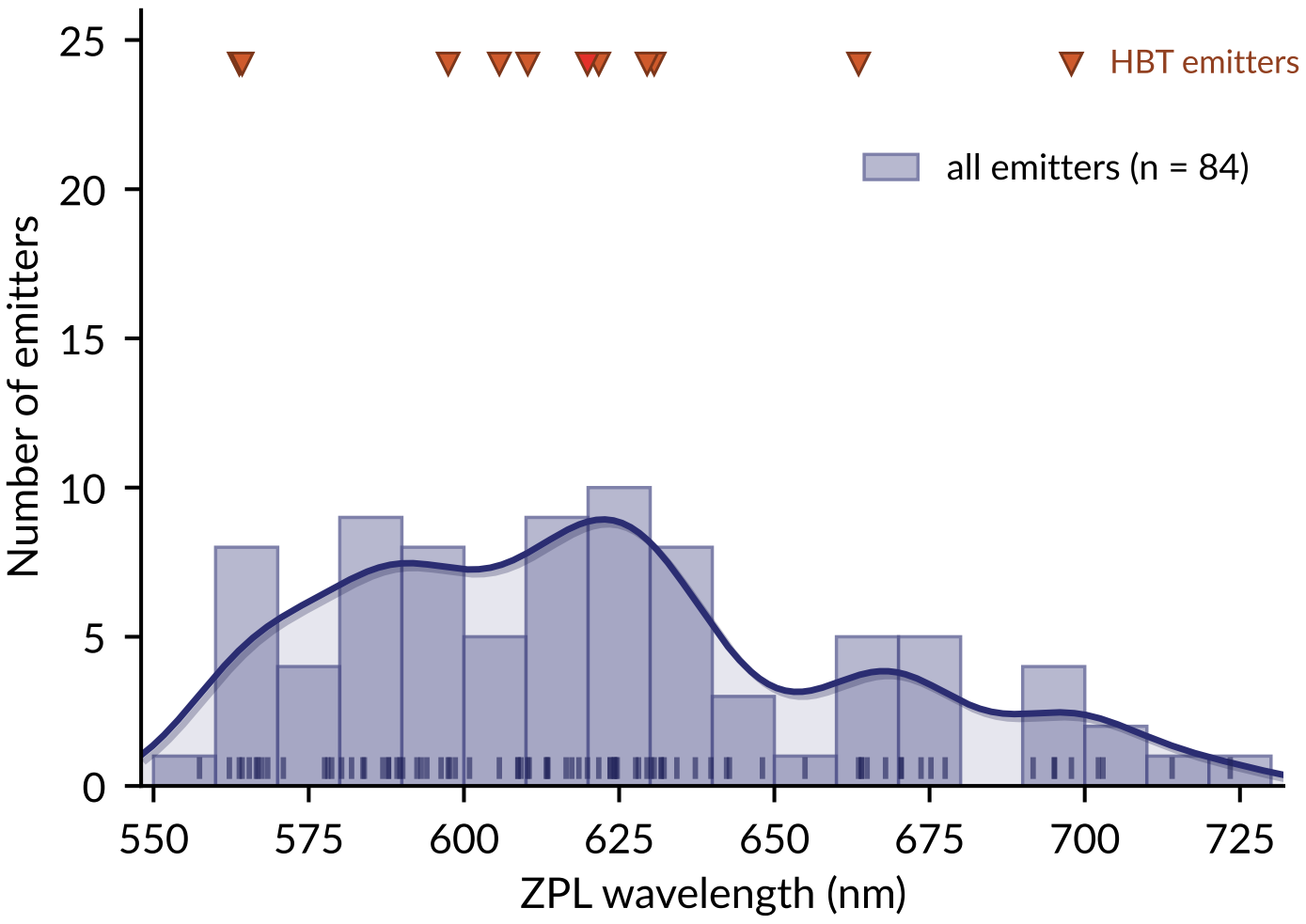


Figure S6: ZPL wavelengths of the 84 emitters (10-nm bins) with a kernel density estimate and individual emitters (ticks); triangles: HBT emitters (E9 in red).

# S2 Band-pass filter of the HBT detectors

The spectrum of E9 transmitted through the band-pass filter was recorded at 44.7 µW. Light is transmitted only between 614.9 nm and 621.0 nm (Figure S7), consistent with a slightly tilted 10 nm filter centered at 620 nm. Both edges are filter edges, since the unfiltered spectrum contains background below 615 nm and phonon-sideband emission above 621 nm. The emission visibility weighted by the measured transmission (0.71) agrees within 0.01 with those of the nominal 615 nm to 625 nm band (0.72) and of the $\pm 5$ nm window used in the main manuscript (0.70). One measurement of E7 (20 MHz, Table S3) was recorded with the long-pass filter only.

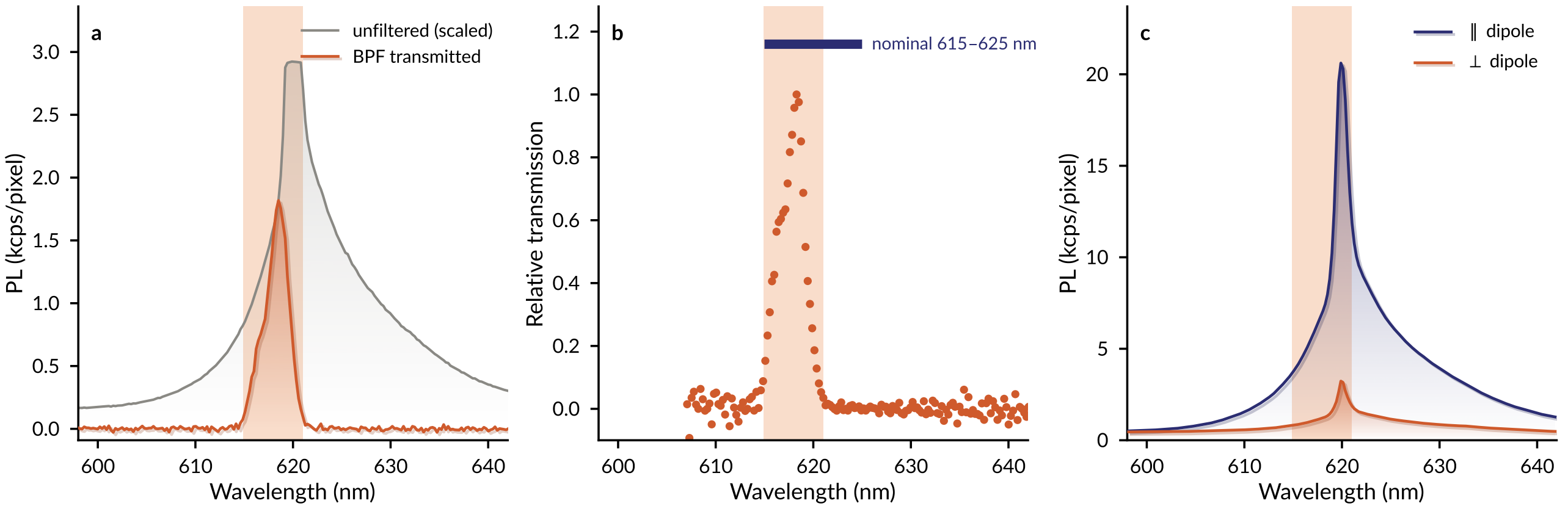


Figure S7: (a) Spectrum of E9 transmitted through the BPF and unfiltered spectrum (excitation series, 276 µW) scaled at 618.5 nm; the flat top of the latter is due to CCD saturation. (b) Ratio of the two spectra (approximate filter shape) and nominal passband. (c) Emission spectra parallel and perpendicular to the dipole; shaded band: measured passband.

# S3 Photon correlation analysis

**Histograms.** Coincidences were histogrammed from the raw time tags (1 ps resolution, channels 1 and 2, 50 ps bins) for delays up to 2 ms. The repetition period was fixed for all emitters ($T_{10} = 100\,000.09$ ps, $T_{20} = T_{10}/2$, $T_{80} = T_{10}/8$). Peak areas were integrated over $|\tau - kT| < T/2$ and normalized to the uncorrelated level $N_1 N_2 T/T_{\mathrm{acq}}$, which gives $g_k$. Three normalizations of the zero-delay area were evaluated: $g_0$ (Poisson), $g_0/\bar{g}_{\pm 1}$ (adjacent peaks; used throughout the main manuscript), and $g_0/g(0^+)$ (bunching envelope extrapolated to zero delay; on-state). The peak areas agree within 0.03 with the histograms of the time-tagger software and to four decimal places with an independent implementation of the correlation algorithm. The statistical uncertainty of $g_0/\bar{g}_{\pm 1}$ follows from Poisson statistics of the peak areas (0.01–0.02 for E9).

**Lifetime and leakage.** The far side peaks ($|k| \geq 3$) were folded and fitted with $A\,e^{-|\tau|/\tau_{\mathrm{r}}} + B$ in the window $2 < |\tau| < \min(0.45\,T, 40\,\mathrm{ns})$, which excludes the instrument response (≈0.5 ns FWHM: detector jitter ≈350 ps each, time tagger ≈20 ps) and the overlap with neighboring peaks (Figure S9). For $T \lesssim 4\tau_{\mathrm{r}}$, the leakage of the neighboring peaks into the zero-delay window was corrected as

$$g_0^{\mathrm{corr}} = \frac{g_0 - L\,\bar{g}_{\pm 1}}{1 - L}, \qquad L = e^{-T/2\tau_{\mathrm{r}}}. \tag{S1}$$

The correction exceeds 0.01 only for the measurements of E7 with BPF and for E10 at 80 MHz. At 80 MHz, the period of 12.5 ns is comparable to the lifetime of E7 (12.6 ns); the peaks overlap strongly, the single-neighbor correction is not applicable, and a fit of the full periodic histogram with the 10-MHz lifetime is ill-conditioned. The 80-MHz value of $g^{(2)}(0)$ of E7 is therefore not used quantitatively. The PL decay of E9 (main manuscript, Figure 2c) was fitted with $Ae^{-t/\tau} + B_0$ from 0.5 to 40 ns after the maximum, giving $\tau = 2.920 \pm 0.004$ ns.

**Bunching envelope.** The side-peak areas were averaged over consecutive periods at both signs of the delay and fitted with $g(\tau) = 1 + \sum_{i=1}^{3} c_i e^{-\tau/\tau_i}$ (bounds: $0 \leq c_1 \leq 50$, $10 \leq \tau_1 \leq 10^4$ ns; $0 \leq c_2 \leq 10$, $10^2 \leq \tau_2 \leq 10^5$ ns; $0 \leq c_3 \leq 1$, $10^4 \leq \tau_3 \leq 10^8$ ns), and $g(0^+) = 1 + \sum c_i$. Fits with a parameter at a bound or with $g(0^+) > 20$ (E4 at 3 and 9 µW, E6 at 10 MHz, E8) extrapolate outside the measured delay range and are not used for on-state values (Table S3, †). For E9 (main manuscript, Figure 3e,f), the log-binned side-peak areas were fitted with $a[1 + c_{\mathrm{f}} e^{-\tau/\tau_{\mathrm{f}}} + c_{\mathrm{s}} e^{-\tau/\tau_{\mathrm{s}}}]$ weighted by Poisson uncertainties (bounds $0.9 \leq a \leq 1.1$, $0 \leq c \leq 2$, $0.1 \leq \tau_{\mathrm{f}} \leq 50$ µs, $1 \leq \tau_{\mathrm{s}} \leq 10^4$ $\mu$s). At 4.5 µW, $\tau_{\mathrm{f}}$ reaches the upper bound, so the two time constants are not separable and only $c_{\mathrm{tot}}$ is used (Table S5).

### S3.1 Normalization for blinking emitters

Two limiting models relate the measured peak areas to the signal fraction. (i) Common slow fluctuations: if the emitter ($s$ photons per pulse, vanishing two-photon probability) and the uncorrelated contribution ($c$ photons per pulse) are modulated by the same slow factor $X(t)$ with $\langle X \rangle = 1$ and $\langle X^2 \rangle = B$, for example by blinking of the emitter together with its local environment or by intensity fluctuations, the Poisson-normalized areas are $g_0 = B(2sc + c^2)/(s + c)^2 = B(1 - \rho^2)$ and $\bar{g}_{\pm 1} = B$ for delays short compared with the fluctuations, with $\rho = s/(s + c)$. The adjacent-peak ratio is then $1 - \rho^2$ independent of $B$, $g_0$ can exceed unity, and the time-averaged emission visibility $V_{\mathrm{em}} = \rho V_{\mathrm{d}}$ refers to the same $\rho$, so that $g_0/\bar{g}_{\pm 1} = 1 - (V_{\mathrm{em}}/V_{\mathrm{d}})^2$; for E7, the adjacent-peak area also equals $1/f$ in this model, independent of the background. (ii) Steady background: consider an emitter that is bright during a fraction $f$ of the time and then emits $s$ photons per pulse with vanishing two-photon probability, superimposed on a steady Poissonian contribution of $c$ photons per pulse, and blinking slowly compared with the repetition period. The Poisson-normalized areas of the zero-delay and adjacent peaks are then

$$g_0 = \frac{2fsc + c^2}{(fs + c)^2} = 1 - \bar{\rho}^2, \qquad \bar{g}_{\pm 1} = \frac{fs^2 + 2fsc + c^2}{(fs + c)^2}, \tag{S2}$$

with the time-averaged signal fraction $\bar{\rho} = fs/(fs + c)$, whereas the bright-state purity is $g^{(2)}_{\mathrm{on}}(0) = 1 - \rho^2_{\mathrm{on}}$ with $\rho_{\mathrm{on}} = s/(s + c)$. For $s \gg c$, both the adjacent-peak ratio $g_0/\bar{g}_{\pm 1}$ and $g^{(2)}_{\mathrm{on}}(0)$ approach $2c/s$, so that the adjacent-peak ratio approximates the bright-state purity to leading order in the background fraction. Solving the two equations for $f$ and $s/c$ with the measured $g_0$ and $\bar{g}_{\pm 1}$ of the measurements used in the main manuscript (Figure 4c) gives the values in Table S2. For the emitters that meet the visibility criterion (Section S6), the bright-state purity follows $1 - V^2_{\pm 5}$ with $r = 0.92$ and a mean deviation of $-0.03$ ($n = 7$; for the unfiltered measurement of E7, $g_0 > 1$ and the model is not applicable), similar to the adjacent-peak ratio for the same seven emitters ($r = 0.92$, $+0.06$). The time-averaged value $g_0$ does not follow the prediction ($r = 0.22$, $n = 8$), because the bright fraction inferred within the model is small for several emitters ($f = 0.05$–$0.18$ for E1, E2, E4, and E11). Such small values for E2 and E4, which show high emission visibilities, indicate that the assumption of a steady background is only approximate; the comparison is therefore a sensitivity test of the normalization rather than a determination of the bright-state purity.

Table S2: Normalizations of the measurements used in the main manuscript (Figure 4c). $g_0$: time-averaged (Poisson-normalized) zero-delay area; $g_0/\bar{g}_{\pm 1}$: adjacent-peak ratio; $f$, $g^{(2)}_{\mathrm{on}}(0)$: bright fraction and bright-state purity from the steady-background model (ii) (mean over runs where two are used).

| | $1 - V^2_{\pm 5}$ | $g_0$ | $g_0/\bar{g}_{\pm 1}$ | $f$ | $g^{(2)}_{\mathrm{on}}(0)$ |
|---|---|---|---|---|---|
| E1 | 0.58 | 0.92 | 0.67 | 0.18 | 0.51 |
| E2 | 0.23 | 0.93 | 0.40 | 0.05 | 0.23 |
| E3 | 0.57 | 0.80 | 0.68 | 0.55 | 0.64 |
| E4 | 0.35 | 0.92 | 0.40 | 0.06 | 0.24 |
| E5 | 0.55 | 0.74 | 0.58 | 0.50 | 0.53 |
| E6 | 0.43 | 0.60 | 0.47 | 0.58 | 0.45 |
| E7 | 0.78 | 1.10 | 0.68 | – | – |
| E8 | 0.73 | 0.82 | 0.68 | 0.47 | 0.62 |
| E9 | 0.51 | 0.21 | 0.18 | 0.79 | 0.17 |
| E11 | 0.85 | 0.98 | 0.90 | 0.16 | 0.76 |

Table S3: All HBT measurements. $f_{\mathrm{rep}}$: repetition rate; $R$: total count rate; $T_{\mathrm{acq}}$: acquisition time; $\tau_{\mathrm{r}}$: lifetime from the peak shape; $g_0$: zero-delay area (Poisson); $\bar{g}_{\pm 1}$: adjacent peaks; $g_0^{\mathrm{corr}}$: leakage-corrected; $g^{(2)}(0) = g_0^{\mathrm{corr}}/\bar{g}_{\pm 1}$; $g(0^+)$: extrapolated envelope; $f_{\mathrm{on}} = 1/g(0^+)$; BPF: band-pass filter in front of the detectors; LP: long-pass filter only; rep.: repeated measurement. †Envelope fit at a bound or extrapolated outside the measured range. ‡Not used quantitatively (overlapping peaks or period-limited lifetime). Dark count rates were below 70 counts/s per detector except for E2 (550 and 450 counts/s).

| | $f_{\mathrm{rep}}$ (MHz) | $P$ ($\mu$W) | | $R$ (kcps) | $T_{\mathrm{acq}}$ (s) | $\tau_{\mathrm{r}}$ (ns) | $g_0$ | $\bar{g}_{\pm 1}$ | $g_0^{\mathrm{corr}}$ | $g^{(2)}(0)$ | $g(0^+)$ | $f_{\mathrm{on}}$ |
|---|---|---|---|---|---|---|---|---|---|---|---|---|
| E1 | 10 | 25 | | 57.6 | 111 | 3.93 | 0.898 | 1.327 | 0.898 | 0.677 | 1.35 | 0.74 |
| E1 | 20 | 51 | | 70.2 | 75 | 2.86 | 0.941 | 1.437 | 0.941 | 0.655 | 1.44 | 0.69 |
| E2 | 20 | 70 | | 43.3 | 235 | 3.80 | 0.935 | 2.333 | 0.933 | 0.400 | 2.31 | 0.43 |
| E3 | 10 | 19 | | 41.2 | 165 | 4.11 | 0.876 | 1.111 | 0.876 | 0.789 | 1.21 | 0.83 |
| E3 | 10 | 52 | | 76.7 | 82 | 4.38 | 0.799 | 1.168 | 0.799 | 0.684 | 1.17 | 0.85 |
| E4 | 10 | 3 | | 13.5 | 917 | 4.67 | 1.016 | 1.245 | 1.016 | 0.816 | 49.9† | – |
| E4 | 10 | 9 | | 21.1 | 354 | 4.27 | 0.921 | 2.320 | 0.921 | 0.397 | 2.28† | – |
| E5 | 10 | 39 | | 53.2 | 98 | 5.60 | 0.691 | 1.212 | 0.691 | 0.570 | 1.22 | 0.82 |
| E5 | 20 | 78 | | 60.9 | 110 | 4.65 | 0.782 | 1.328 | 0.779 | 0.587 | 1.35 | 0.74 |
| E6 | 10 | 48 | | 82.3 | 73 | 3.75 | 0.673 | 1.254 | 0.673 | 0.537 | 1.32† | – |
| E6 | 20 | 96 | | 134.7 | 114 | 3.69 | 0.536 | 1.308 | 0.535 | 0.409 | 1.34 | 0.75 |
| E7 | 10 | 44 | BPF | 10.9 | 301 | 12.61 | 0.627 | 4.191 | 0.558 | 0.133 | 4.36 | 0.23 |
| E7 | 20 | 88 | BPF | 10.7 | 245 | 10.09 | 1.730 | 7.188 | 1.230 | 0.171 | 7.62 | 0.13 |
| E7 | 20 | 88 | LP | 69.5 | 75 | 5.45 | 1.102 | 1.621 | 1.097 | 0.677 | – | – |
| E7 | 80 | 352 | BPF | 62.4 | 105 | 2.00 | 1.042 | 3.071 | 0.949 | 0.309‡ | 3.34 | 0.30 |
| E8 | 10 | 46 | | 91.0 | 128 | 5.05 | 0.817 | 1.205 | 0.817 | 0.678 | 50.8† | – |
| E9 | 10 | 4.5 | | 16.5 | 98 | 3.20 | 0.272 | 1.301 | 0.272 | 0.209 | – | – |
| E9 | 10 | 4.5 | rep. | 12.5 | 486 | 3.22 | 0.350 | 1.399 | 0.350 | 0.250 | – | – |
| E9 | 10 | 14.8 | | 40.2 | 86 | 3.01 | 0.208 | 1.198 | 0.208 | 0.174 | – | – |
| E9 | 10 | 28 | | 55.2 | 88 | 2.91 | 0.213 | 1.209 | 0.213 | 0.177 | – | – |
| E9 | 10 | 45 | | 70.5 | 95 | 3.00 | 0.229 | 1.206 | 0.229 | 0.190 | – | – |
| E9 | 10 | 67 | | 73.7 | 88 | 2.99 | 0.289 | 1.198 | 0.289 | 0.241 | – | – |
| E9 | 10 | 125 | | 80.3 | 98 | 2.98 | 0.383 | 1.174 | 0.383 | 0.326 | – | – |
| E9 | 10 | 294 | | 84.8 | 91 | 3.05 | 0.563 | 1.136 | 0.563 | 0.496 | – | – |
| E10 | 10 | 44 | | 241.2 | 33 | 5.32 | 0.425 | 1.128 | 0.425 | 0.377 | 1.17 | 0.85 |
| E10 | 80 | 285 | | 1203 | 18 | 2.20 | 0.505 | 1.171 | 0.464 | 0.396‡ | – | – |
| E11 | 10 | 55 | | 40.5 | 90 | 4.74 | 0.982 | 1.092 | 0.982 | 0.899 | 1.14 | 0.88 |

At 80 MHz ($T = 12.5\,\mathrm{ns}$), $\tau_{\mathrm{r}}$ (PL lifetime) from the folded peaks is limited by the period and underestimates the lifetime of E7 and E10. The emission HWP and PBS were removed from the collection path for all HBT measurements.

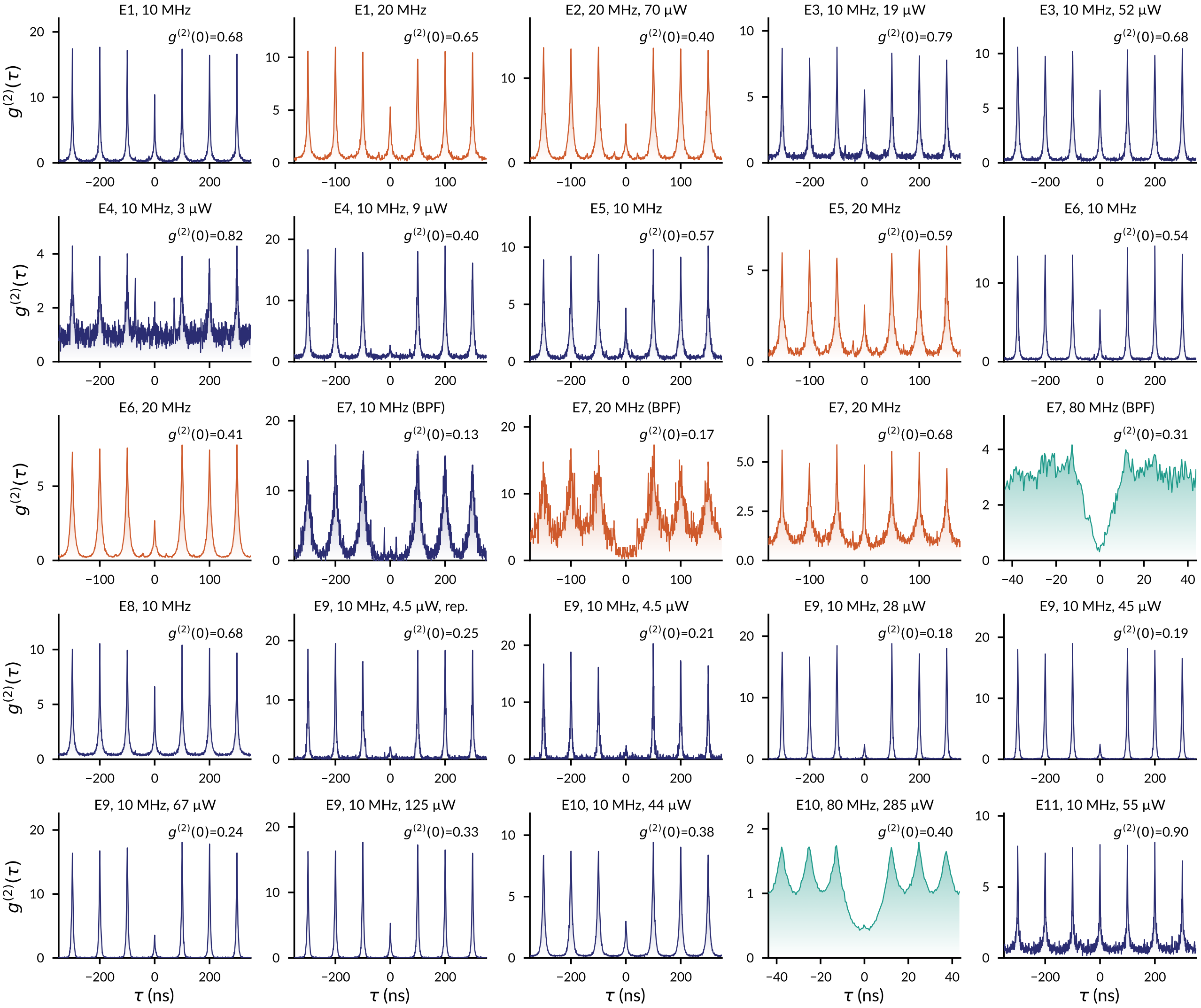


Figure S8: Coincidence histograms of all HBT measurements (Poisson-normalized, 0.5-ns bins), except those shown in the main manuscript (Figures 3a and 5a). Blue: 10 MHz; orange: 20 MHz; green: 80 MHz. $g^{(2)}(0)$: adjacent-peak normalization.

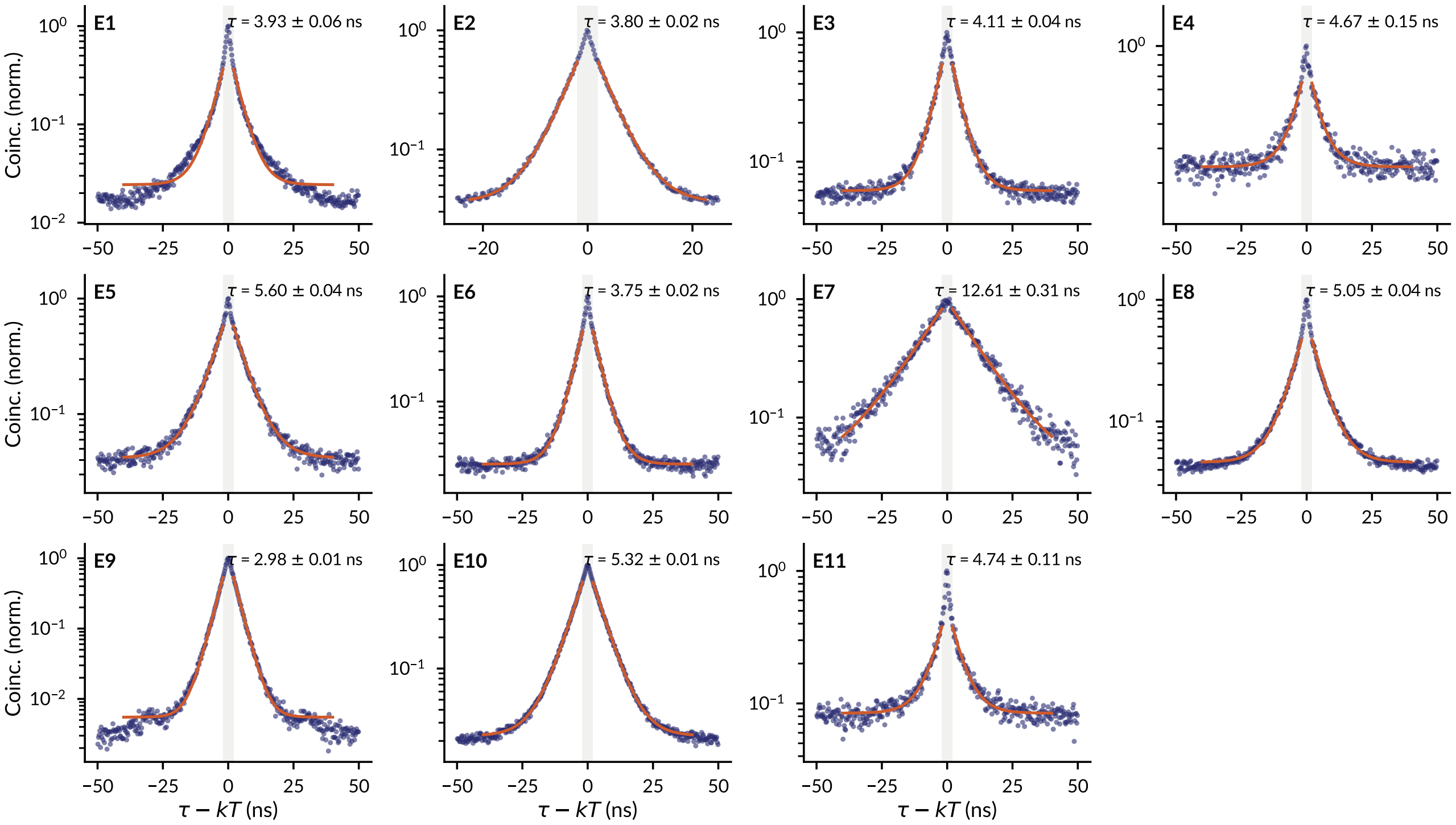


Figure S9: Folded far side peaks ($|k| \geq 3$) with two-sided exponential fits (solid) in the fit window; gray band: excluded region $|\tau - kT| < 2\,\text{ns}$.

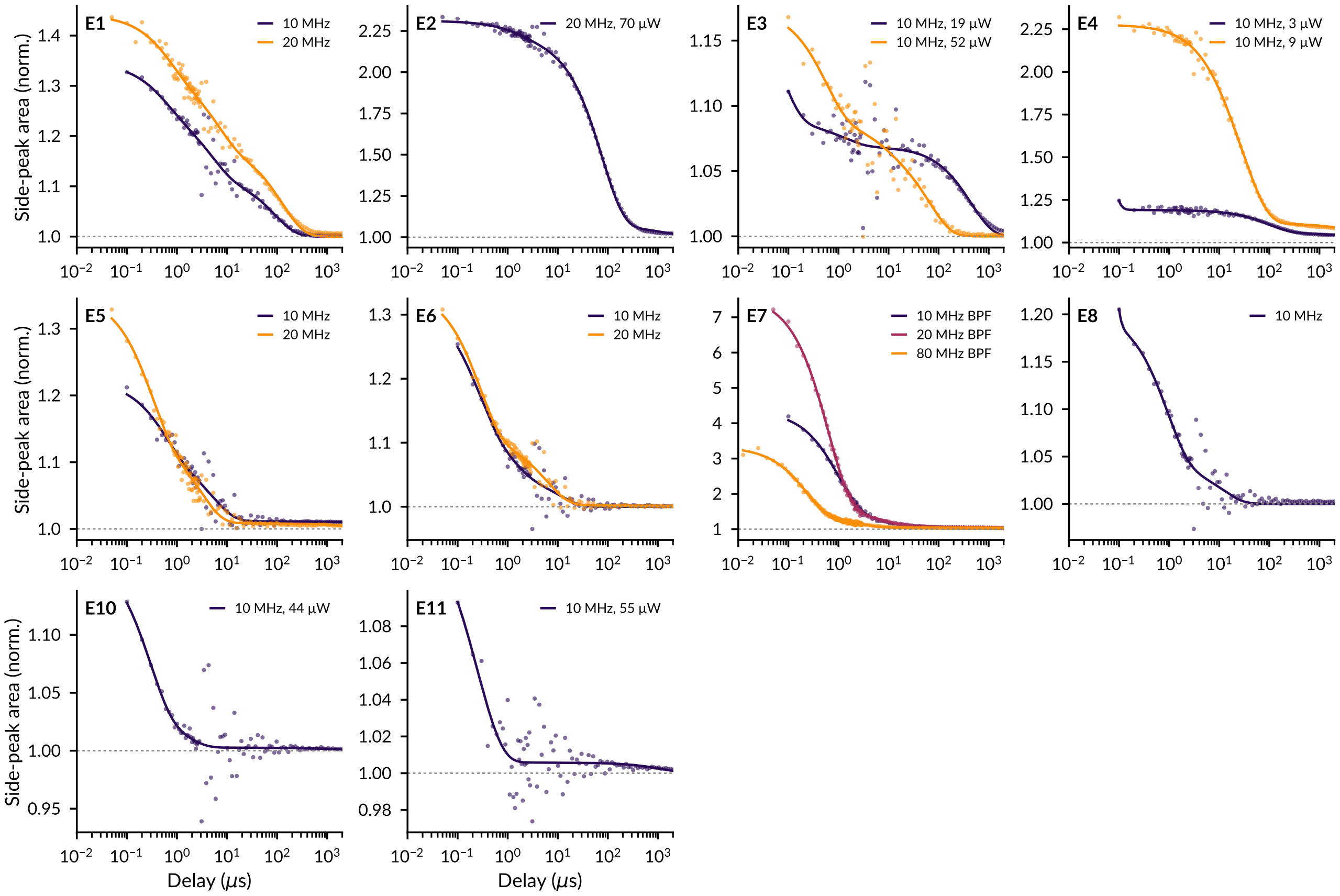


Figure S10: Period-averaged side-peak areas versus delay with triple-exponential fits.

# S4 Power-dependent photon statistics of E9

The count rates and $g^{(2)}(0)$ values of all eight measurements were fitted simultaneously with $R = S + C + R_{\text{dark}}$ and $g^{(2)}(0) = 1 - (S/R)^2$, $S = A(1 + \kappa t)[1 - e^{-P/P_{\text{sat}}}]$, $C = BP^n$ ($R_{\text{dark}} = 80$ counts/s, total of both detectors), using a relative uncertainty of 2% for the count rates and the statistical uncertainty of $g^{(2)}(0)$ (floor 0.01). The exponential form describes the saturation for pulsed excitation with full relaxation between pulses. Fitting the adjacent-peak ratio with $1 - (S/R)^2$ corresponds to the common-fluctuation model of Section S3.1, in which the signal and the uncorrelated contribution share the slow fluctuations. Bounds: $0 \leq A \leq 10^7$ counts/s, $0 \leq P_{\text{sat}} \leq 10^4$ $\mu$W, $|\kappa| \leq 5\%$/min, $0 \leq B$, $0 \leq n \leq 3$; none is reached; 40 starting points. Result: $A = 74.7 \pm 1.3$ kcounts/s, $P_{\text{sat}} = 20.1 \pm 0.5$ $\mu$W, $\kappa = -0.77 \pm 0.06\%$/min, $B = 610 \pm 46$ counts/s/$\mu$W$^n$, $n = 0.649 \pm 0.017$, with $\chi^2/\text{dof} = 1.31$ (11 degrees of freedom, $p = 0.21$); uncertainties scaled by $\sqrt{\chi^2/\text{dof}}$. All standardized residuals are within $\pm 2.6$ (count rates) and $\pm 0.7$ ($g^{(2)}(0)$). The leave-one-out predictions deviate from the measured $g^{(2)}(0)$ by at most 0.024 (1.6 standard errors, repeated measurement at 4.5 µW). At the highest power, the fast bunching component ($\tau_{\text{f}} = 0.11$ µs) decays on the scale of the repetition period, so that the adjacent peaks contain part of the bunching; normalizing $g_0$ to the bunching envelope extrapolated to zero delay instead of the adjacent peaks gives 0.46 instead of 0.50 at 294 µW, a systematic difference larger than the statistical uncertainty. Since the repetition period at 80 MHz (12.5 ns) is long compared with the decay times of the dipole and of the uncorrelated emission, both contributions respond to the individual pulses and $\rho$ depends on the pulse energy; the polarization series (279 µW at 80 MHz, 3.5 pJ) therefore corresponds to 35 µW at 10 MHz, where the model gives $\rho = 0.91$ at the start of the $g^{(2)}$ series and 0.93 when the dimming is extrapolated to the time of the polarization series. Independently, $g^{(2)}(0) = 0.177$ measured at 2.8 pJ corresponds to $\rho = \sqrt{1 - 0.177} = 0.91$, and the ratio of the window and line-only visibilities gives $0.70/0.77 = 0.91$.

**Model comparison.** The rational saturation form $S \propto P/(P + P_{\text{sat}})$ gives $\chi^2/\text{dof} = 4.1$ ($A = 95.6$ kcounts/s, $P_{\text{sat}} = 20.9$ $\mu$W, $\kappa = -1.08\%$/min, $n = 0.66$, $\rho = 0.79$ at 279 µW and 10 MHz), mainly because of the count rates; the background exponent and the signal fractions are nearly unchanged. Two independent single emitters with exponential saturation, $g^{(2)}(0) = 1 - (S_1^2 + S_2^2)/R^2$, with the dimming applied to one or both emitters (five parameters), give $\chi^2/\text{dof} = 10.7$ and 13.6, respectively, and are rejected. A linear or saturable uncorrelated contribution describes the data considerably worse, and models without the dimming term underestimate $g^{(2)}(0)$ of the repeated measurement.

Table S4: Power-dependent measurements of E9 in the order of acquisition, the model (exponential saturation), and the leave-one-out (LOO) prediction; $\rho = S/R$.

| $t$ (min) | $P$ ($\mu$W) | $R$ (kcps) | $R_{\text{fit}}$ (kcps) | $g^{(2)}(0)$ | fit | LOO | $\rho$ |
| --- | --- | --- | --- | --- | --- | --- | --- |
| 0.0 | 45.0 | 70.5 | 74.1 | $0.190 \pm 0.011$ | 0.187 | 0.183 | 0.901 |
| 6.4 | 4.5 | 16.5 | 16.0 | $0.209 \pm 0.020$ | 0.202 | 0.202 | 0.894 |
| 9.7 | 14.8 | 40.2 | 39.7 | $0.174 \pm 0.012$ | 0.173 | 0.173 | 0.910 |
| 13.6 | 28.0 | 55.2 | 55.7 | $0.177 \pm 0.011$ | 0.184 | 0.185 | 0.903 |
| 16.1 | 67.0 | 73.7 | 72.6 | $0.241 \pm 0.011$ | 0.243 | 0.244 | 0.870 |
| 18.3 | 125.0 | 80.3 | 78.2 | $0.326 \pm 0.011$ | 0.328 | 0.330 | 0.820 |
| 25.2 | 294.0 | 84.8 | 84.8 | $0.496 \pm 0.011$ | 0.495 | 0.493 | 0.711 |
| 33.6 | 4.5 | 12.5 | 12.8 | $0.250 \pm 0.015$ | 0.247 | 0.226 | 0.868 |

Table S5: Bunching parameters of E9 (main manuscript, Figure 3e,f). $c_{\mathrm{tot}} = c_{\mathrm{f}} + c_{\mathrm{s}}$. $^{\dagger}$At the upper bound.

| $P$ ($\mu$W) | | $c_{\mathrm{f}}$ | $\tau_{\mathrm{f}}$ ($\mu$s) | $c_{\mathrm{s}}$ | $\tau_{\mathrm{s}}$ ($\mu$s) | $c_{\mathrm{tot}}$ |
|---|---|---|---|---|---|---|
| 4.5 | | 0.069 | $50^{\dagger}$ | 0.148 | 349 | 0.217 |
| 4.5 | rep. | 0.055 | $50^{\dagger}$ | 0.238 | 511 | 0.292 |
| 14.8 | | 0.111 | 2.85 | 0.091 | 70.1 | 0.202 |
| 28 | | 0.150 | 1.18 | 0.061 | 30.8 | 0.211 |
| 45 | | 0.181 | 0.62 | 0.051 | 14.9 | 0.232 |
| 67 | | 0.182 | 0.46 | 0.048 | 10.8 | 0.230 |
| 125 | | 0.183 | 0.26 | 0.051 | 6.0 | 0.234 |
| 294 | | 0.155 | 0.11 | 0.078 | 2.9 | 0.233 |

# S5 Repetition-rate dependence of E7

**Measurement sequence.** On the day of the measurements, the excitation and emission polarization series of E7 were recorded between 11:50 and 12:04 (292–297 µW), the measurement without band-pass filter (20 MHz) at 12:13, the measurements with band-pass filter at 80, 20, and 10 MHz between 14:44 and 15:06, and the power series at 80 and 10 MHz between 15:50 and 17:24. The measurement closest in time to the polarization series is used in the main manuscript (Figure 4c).

**On-fraction.** The apparent on-fraction was estimated as $1/g(100\,\mathrm{ns})$, where $g(100\,\mathrm{ns})$ is the period-averaged side-peak area at 100 ns, from the time-tagger histograms (BPF in front of the detectors, ±200 ns). This estimator assumes that the background is negligible or fluctuates together with the emitter (Section S3.1); the on-state $g^{(2)}(0)$ is $\leq 0.26$ for all points except the three highest-power 10-MHz points (0.38–0.57). The estimator overestimates $f_{\mathrm{on}}$ when the bunching decays within 100 ns. All 16 points were fitted jointly with $f_{\mathrm{on}} = 1/[1 + (E_{50}/sE)^n]$, $s = 1$ (10 MHz) and $s = s_{80}$ (80 MHz), bounds $0.1 \leq E_{50} \leq 10^3$ pJ, $0.2 \leq n \leq 10$, $0.1 \leq s_{80} \leq 20$: $E_{50} = 9.8 \pm 0.8$ pJ, $n = 1.68 \pm 0.15$, $s_{80} = 1.68 \pm 0.19$ ($E_{50} = 5.8$ pJ at 80 MHz), rms residual 0.05. Excluding the three highest-power 10-MHz points gives $E_{50} = 9.8 \pm 0.9$ pJ, $n = 1.71 \pm 0.18$, $s_{80} = 1.67 \pm 0.21$. Excluding the two lowest 80-MHz powers, where the bunching envelope is not resolved within the ±200 ns histograms, gives $E_{50} = 9.8 \pm 0.5$ pJ, $n = 1.73 \pm 0.10$, $s_{80} = 1.67 \pm 0.11$ (rms 0.03). As an alternative estimator, the bunching envelope was extrapolated to zero delay: at 80 MHz with the fitted envelope amplitude $a(1 + Ce^{-\tau/\tau_b})$ of the peaks at 25–190 ns; at 10 MHz, where only the 100 ns peak is available, with decay times of 0.5–2 µs. This gives $n = 1.03$–$1.04$ and $s_{80} = 1.98$–$2.20$. The scale factor between the repetition rates (≈2, compared with 8 expected for a dependence on the average power) is therefore robust, whereas the exponent depends on the estimator.

Table S6: Repetition-rate series of E7 (BPF) in the order of acquisition within each rate. $E$: pulse energy; $f_{\mathrm{on}} = 1/g(100\,\mathrm{ns})$: apparent on-fraction; $g^{(2)}_{\mathrm{on}}(0)$: on-state value (approximate at 80 MHz, where the peaks overlap strongly).

| 10 MHz | | | | | | 80 MHz | | | | | |
|---|---|---|---|---|---|---|---|---|---|---|---|
| $P$ ($\mu$W) | $E$ (pJ) | $R$ (kcps) | $g(100\,\mathrm{ns})$ | $f_{\mathrm{on}}$ | $g^{(2)}_{\mathrm{on}}(0)$ | $P$ ($\mu$W) | $E$ (pJ) | $R$ (kcps) | $g(100\,\mathrm{ns})$ | $f_{\mathrm{on}}$ | $g^{(2)}_{\mathrm{on}}(0)$ |
| 24 | 2.4 | 5.5 | 7.42 | 0.13 | 0.13 | 21 | 0.26 | 3.5 | 5.84 | 0.17 | 0.26 |
| 40 | 4.0 | 9.3 | 5.21 | 0.19 | 0.13 | 80 | 1.00 | 8.2 | 10.67 | 0.09 | 0.16 |
| 83 | 8.3 | 21.8 | 2.35 | 0.43 | 0.15 | 152 | 1.90 | 17.4 | 7.37 | 0.14 | 0.10 |
| 144 | 14.4 | 31.5 | 1.51 | 0.66 | 0.19 | 246 | 3.08 | 37.2 | 4.50 | 0.22 | 0.13 |
| 262 | 26.2 | 37.1 | 1.24 | 0.81 | 0.24 | 364 | 4.55 | 61.6 | 2.91 | 0.34 | 0.18 |
| 526 | 52.6 | 43.3 | 1.09 | 0.92 | 0.38 | 506 | 6.33 | 96.9 | 1.92 | 0.52 | 0.18 |
| 840 | 84.0 | 46.5 | 1.04 | 0.96 | 0.50 | 871 | 10.9 | 151.4 | 1.27 | 0.79 | 0.21 |
| 1028 | 102.8 | 50.3 | 1.01 | 0.99 | 0.57 | 1082 | 13.5 | 171.3 | 1.16 | 0.86 | 0.24 |

# S6 Statistics and spectral-window dependence of the polarization–purity correlation

For each emitter, the measurement closest in pulse energy and then in time to the polarization series (80 MHz) is used (E1, E5, E6: mean of the 10- and 20-MHz measurements at the same pulse energy; E3: 52 µW; E4: 9 µW, 0.9 pJ compared with 4.1 pJ for the polarization series, the highest available; E7: 20 MHz without BPF, 9 min after the series; E9: 28 µW, 2.8 pJ compared with 3.5 pJ; E10: 44 µW, since the 80-MHz values of E7 and E10 are not quantitative); the pulse energies of all other runs agree with those of the polarization series within a factor of 1.3, and the error bars span all measurements of an emitter. The prediction $1 - V_{\pm5}^2$ is applied to the emitters with a line-only emission visibility of at least 0.8 (E1–E8, 0.87–0.98); E9 (0.77), E11 (0.45), and E10 (0.35) do not meet this criterion, and any value between 0.78 and 0.86 gives the same selection. For the eight emitters: Pearson $r = 0.91$ ($p = 0.002$), Fisher 95% confidence interval 0.57–0.98, leave-one-out range 0.87–0.94, Spearman 0.81 ($p = 0.015$); mean deviation $g^{(2)}(0) - (1 - V_{\pm5}^2) = +0.040$, mean absolute deviation 0.078, rms deviation 0.090; linear fit $g^{(2)}(0) = (0.24 \pm 0.07) + (0.63 \pm 0.12)(1 - V_{\pm5}^2)$ with a 95% prediction interval of $\pm 0.15$ at the mean predictor ($\pm 0.17$ at the ends of the observed range). Without E7 ($n = 7$): $r = 0.92$; with the full-spectrum visibility of E7 (0.13), which matches the unfiltered detection of its closest measurement, instead of $V_{\pm5}$: $r = 0.83$ ($p = 0.011$), and E7 is still rejected by the threshold. Including E9 and E11 ($n = 10$): $r = 0.75$; including all 11 emitters: $r = 0.50$ ($p = 0.12$). For E9, Equation (3) of the main manuscript with $V_{\mathrm{d}} = 0.77$ gives 0.17, compared with the measured 0.177. With the endpoint used for the correlation, the threshold $V_{\pm5} \geq 0.70$ selects 3 of 3 emitters with $g^{(2)}(0) < 0.5$ and rejects 5 of 5 others (exact 95% intervals 29–100% and 48–100%); if the filtered 10-MHz value of E7 (0.13) were used instead, E7 would be a false negative. The Pearson coefficients for other windows are 0.79 ($\pm 1.5$ nm), 0.88 ($\pm 3$ nm), 0.93 ($\pm 10$ nm), and 0.74 (full spectrum) (Figure S11).

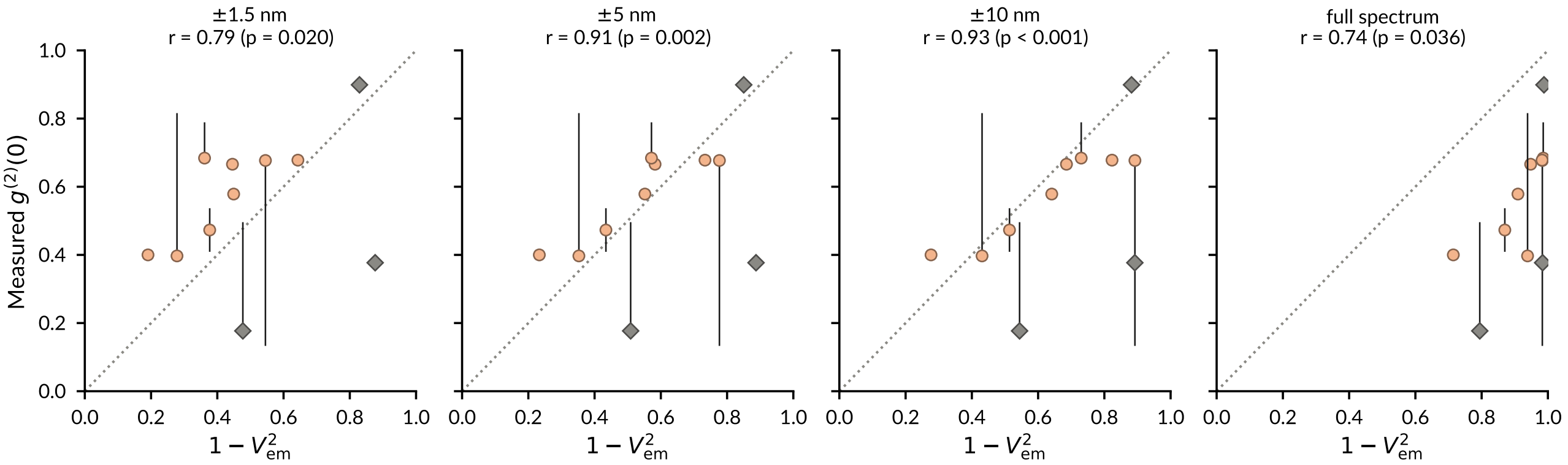


Figure S11: Measured $g^{(2)}(0)$ versus $1 - V_{\mathrm{em}}^2$ for four spectral windows; circles: emitters with a line-only visibility of at least 0.8 (used for $r$); diamonds: E9, E10, and E11; dotted line: $g^{(2)}(0) = 1 - V_{\mathrm{em}}^2$.

**Full population.** For each emitter, the coincidence histogram was inspected in real time after the polarization series, and HBT measurements were recorded only when a zero-delay dip was visible (E1–E11). Figure S12 and Table S7 give $V_{\pm5}$, computed as in Table 1, for all 84 emitters. The 73 emitters without a recorded HBT measurement have a median $V_{\pm5}$ of 0.38 (interquartile range 0.24–0.54) compared with 0.65 (0.49–0.73) for the 11 HBT emitters (Mann–Whitney $p = 0.002$); 52 of them have $V_{\pm5} < 0.5$, and their median ZPL count rate is 3.5 kcounts/s compared with 13.9 kcounts/s ($p = 0.0002$). Of the 84 emitters, 39 have a line-only visibility of at least 0.8 (eight HBT emitters and 31 others). The threshold $V_{\pm5} \geq 0.70$ selects five of the 73 emitters without HBT measurement (7%), all of which meet the line-only criterion; four of these five are dimmer than all single-photon emitters, and two were noted to blink strongly during the measurements.

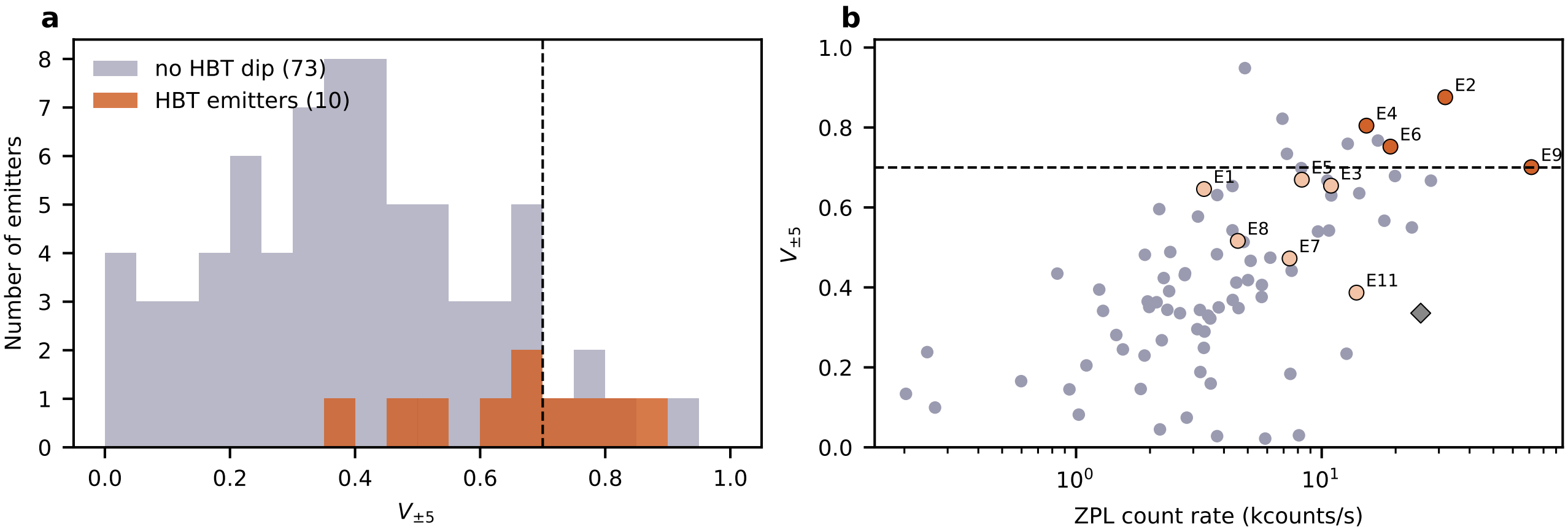


Figure S12: (a) $V_{\pm 5}$ of the 73 emitters without a recorded HBT measurement and of the ten HBT emitters (E10 excluded); dashed line: threshold of 0.70; E9 lies at the threshold ($V_{\pm 5} = 0.70$) but does not meet the line-only criterion. (b) $V_{\pm 5}$ versus ZPL count rate; dark (light) orange: HBT emitters with $g^{(2)}(0) < 0.5$ ($\geq 0.5$); diamond: E10; gray: emitters without a recorded HBT measurement.

Table S7: Polarization data of all 84 emitters (drift-corrected). $\lambda$: ZPL wavelength (nm); $V_{\mathrm{em}}$, $V_{\mathrm{ex}}$: line-only emission and excitation visibilities; $V_{\pm 5}$: emission visibility within $\pm 5$ nm; $\phi_{\mathrm{em}}$, $\phi_{\mathrm{ex}}$: emission and excitation axes (deg; excitation values indicative, Section S1.3). Line-only values slightly above 1 occur when the minimum spectrum at the ZPL lies below the averaged local baseline (structured background within 4–8 nm); they are baseline-derived estimates, not physical degrees of polarization. Membership in the line-only criterion and in the threshold uses unrounded values (DRT40 of 70-1B: $V_{\mathrm{em}} = 0.7995$; DRT33 of 70-1B: $V_{\pm 5} = 0.698$).

| Sample | Site | | $\lambda$ | $V_{\mathrm{em}}$ | $V_{\mathrm{ex}}$ | $V_{\pm 5}$ | $\phi_{\mathrm{em}}$ | $\phi_{\mathrm{ex}}$ | Sample | Site | | $\lambda$ | $V_{\mathrm{em}}$ | $V_{\mathrm{ex}}$ | $V_{\pm 5}$ | $\phi_{\mathrm{em}}$ | $\phi_{\mathrm{ex}}$ |
|---|---|---|---|---|---|---|---|---|---|---|---|---|---|---|---|---|---|
| 70-1B | DRT28 | | 557.4 | 0.75 | 0.56 | 0.67 | 59 | 150 | 70-1D | DRT5 | | 589.7 | 0.77 | 0.23 | 0.48 | 165 | 76 |
| 70-1B | DRT39 | E11 | 564.3 | 0.45 | 0.28 | 0.39 | 54 | 79 | 70-1D | DRT10 | | 594.0 | 0.74 | 0.44 | 0.17 | 108 | 138 |
| 70-1B | DRT21 | | 570.9 | 0.81 | 0.03 | 0.57 | 132 | 162 | 70-1D | DRT8 | E5 | 605.7 | 0.87 | 0.14 | 0.67 | 82 | 153 |
| 70-1B | RT 9 | | 578.1 | 0.01 | 0.51 | 0.03 | 143 | 164 | 70-1D | DRT11 | E6 | 621.7 | 0.88 | 0.34 | 0.75 | 19 | 4 |
| 70-1B | DRT32 | | 580.3 | 0.09 | 0.07 | 0.08 | 86 | 9 | 70-1D | DRT15 | E7 | 629.5 | 0.91 | 0.56 | 0.47 | 111 | 149 |
| 70-1B | DRT23 | | 592.4 | 0.79 | 0.70 | 0.58 | 48 | 166 | 70-1D | DRT12 | | 691.7 | 1.01 | 0.55 | 0.48 | 7 | 151 |
| 70-1B | DRT35 | | 593.1 | 0.87 | 0.64 | 0.10 | 13 | 159 | 70-1D | DRT6 | | 714.1 | 0.67 | 0.77 | 0.33 | 51 | 149 |
| 70-1B | DRT37 | | 600.9 | 0.91 | 0.09 | 0.39 | 111 | 9 | 70-2A | DRT4 | | 566.6 | 0.83 | 0.52 | 0.64 | 81 | 49 |
| 70-1B | DRT24 | | 608.7 | 0.38 | 0.23 | 0.28 | 11 | 34 | 70-2A | DRT9 | | 567.5 | 0.77 | 0.39 | 0.68 | 59 | 150 |
| 70-1B | RT 17 | | 608.7 | 0.09 | 0.58 | 0.07 | 29 | 147 | 70-2A | DRT1 | E8 | 597.5 | 0.87 | 0.44 | 0.52 | 27 | 178 |
| 70-1B | RT 20 | | 609.2 | 0.90 | 0.33 | 0.36 | 70 | 77 | 70-2A | DRT8 | | 623.5 | 0.67 | 0.83 | 0.27 | 30 | 160 |
| 70-1B | DRT33 | | 624.5 | 0.96 | 0.26 | 0.70 | 17 | 163 | 70-2A | DRT2 | | 639.8 | 0.23 | 0.24 | 0.18 | 166 | 170 |
| 70-1B | DRT30 | | 624.7 | 0.93 | 0.17 | 0.73 | 164 | 54 | 70-2A | DRT6 | | 642.3 | 0.28 | 0.13 | 0.16 | 14 | 46 |
| 70-1B | DRT36 | | 631.8 | 0.77 | 0.40 | 0.54 | 6 | 16 | 70-2A | DRT10 | | 670.4 | 0.75 | 0.55 | 0.44 | 78 | 64 |
| 70-1B | RT 11 | | 648.1 | 0.05 | 0.38 | 0.02 | 105 | 154 | 70-2B | DRT7 | | 581.9 | 0.75 | 0.54 | 0.41 | 66 | 152 |
| 70-1B | RT 10 | | 654.9 | 0.03 | 0.30 | 0.03 | 20 | 172 | 70-2B | DRT12 | | 616.5 | 0.71 | 0.29 | 0.37 | 108 | 132 |
| 70-1B | DRT40 | | 664.0 | 0.80 | 0.76 | 0.23 | 156 | 155 | 70-2B | DRT10 | | 618.5 | 0.95 | 0.15 | 0.47 | 33 | 141 |
| 70-1B | DRT34 | | 664.9 | 0.83 | 0.16 | 0.63 | 68 | 15 | 70-2B | DRT9 | E9 | 619.9 | 0.77 | 0.38 | 0.70 | 65 | 159 |
| 70-1B | DRT26 | | 673.6 | 1.04 | 0.31 | 0.49 | 127 | 151 | 70-2B | DRT11 | | 632.2 | 0.76 | 0.28 | 0.38 | 81 | 58 |
| 70-1B | DRT29 | | 702.2 | 0.95 | 0.22 | 0.63 | 83 | 165 | 70-2B | DRT6 | | 723.4 | 0.92 | 0.41 | 0.65 | 28 | 178 |
| 70-1B | RT 12 | | 702.9 | 0.07 | 0.57 | 0.04 | 4 | 158 | 70-2C | DRT24 | | 584.0 | 0.50 | 0.23 | 0.15 | 30 | 126 |
| 70-1C | DRT24 | | 562.2 | 0.71 | 0.11 | 0.23 | 158 | 65 | 70-2C | DRT4 | | 586.9 | 0.61 | 0.63 | 0.30 | 59 | 164 |
| 70-1C | RT 17 | E2 | 563.8 | 0.93 | 0.52 | 0.88 | 65 | 159 | 70-2C | DRT6 | | 587.9 | 0.57 | 0.23 | 0.41 | 40 | 158 |
| 70-1C | RT 16 | | 565.4 | 1.03 | 0.25 | 0.54 | 157 | 66 | 70-2C | DRT25 | | 589.2 | 0.74 | 0.45 | 0.24 | 66 | 156 |
| 70-1C | RT 8 | | 577.6 | 1.07 | 0.84 | 0.82 | 150 | 72 | 70-2C | DRT13 | | 597.7 | 0.85 | 0.40 | 0.35 | 136 | 144 |
| 70-1C | DRT27 | | 578.7 | 0.94 | 0.25 | 0.76 | 137 | 112 | 70-2C | DRT2 | | 598.6 | 0.97 | 0.10 | 0.67 | 46 | 162 |
| 70-1C | RT 12 | | 583.7 | 0.76 | 0.56 | 0.20 | 169 | 67 | 70-2C | DRT5 | E10 | 610.3 | 0.35 | 0.40 | 0.34 | 153 | 69 |
| 70-1C | RT 7 | | 587.9 | 0.65 | 0.33 | 0.34 | 180 | 48 | 70-2C | DRT11 | | 610.5 | 0.69 | 0.70 | 0.35 | 73 | 157 |
| 70-1C | DRT28 | | 590.1 | 0.49 | 0.62 | 0.32 | 115 | 123 | 70-2C | DRT20 | | 613.3 | 0.71 | 0.42 | 0.47 | 60 | 164 |
| 70-1C | RT 2 | | 596.3 | 1.01 | 0.52 | 0.13 | 36 | 160 | 70-2C | DRT18 | | 613.5 | 0.66 | 0.57 | 0.24 | 162 | 84 |
| 70-1C | DRT32 | | 613.5 | 0.97 | 0.17 | 0.60 | 87 | 148 | 70-2C | DRT1 | | 617.4 | 0.79 | 0.46 | 0.35 | 110 | 109 |
| 70-1C | DRT30 | | 624.2 | 0.83 | 0.70 | 0.77 | 75 | 163 | 70-2C | DRT16 | | 624.2 | 0.47 | 0.61 | 0.25 | 56 | 161 |
| 70-1C | DRT23 | | 628.1 | 0.95 | 0.06 | 0.42 | 1 | 103 | 70-2C | DRT10 | | 627.7 | 0.95 | 0.28 | 0.44 | 101 | 132 |
| 70-1C | RT 3 | | 630.2 | 0.93 | 0.68 | 0.39 | 50 | 157 | 70-2C | DRT3 | | 631.8 | 0.84 | 0.28 | 0.42 | 128 | 147 |
| 70-1C | DRT21 | E3 | 630.6 | 0.96 | 0.75 | 0.65 | 159 | 154 | 70-2C | DRT7 | | 664.0 | 0.73 | 0.47 | 0.55 | 169 | 159 |
| 70-1C | RT 4 | | 634.3 | 1.01 | 0.76 | 0.43 | 68 | 150 | 70-2C | DRT19 | | 670.4 | 0.21 | 0.98 | 0.19 | 40 | 147 |
| 70-1C | RT 15 | | 637.3 | 0.79 | 0.61 | 0.51 | 158 | 61 | 70-2C | DRT9 | | 677.5 | 0.90 | 0.34 | 0.43 | 55 | 133 |
| 70-1C | DRT26 | E4 | 663.6 | 0.93 | 0.40 | 0.80 | 160 | 173 | 70-2D | DRT5 | | 566.8 | 0.44 | 0.15 | 0.14 | 148 | 88 |
| 70-1C | DRT22 | | 667.9 | 0.45 | 0.17 | 0.29 | 49 | 154 | 70-2D | DRT1 | | 623.5 | 0.85 | 0.61 | 0.34 | 51 | 1 |
| 70-1C | RT 10 | | 675.2 | 1.00 | 0.53 | 0.34 | 35 | 54 | 70-2D | DRT4 | | 642.8 | 0.68 | 0.81 | 0.34 | 68 | 155 |
| 70-1C | RT 6 | E1 | 697.9 | 0.98 | 0.55 | 0.65 | 69 | 36 | 70-2D | DRT10 | | 695.1 | 1.07 | 0.77 | 0.95 | 157 | 152 |
| 70-1D | DRT13 | | 568.4 | 0.82 | 0.76 | 0.54 | 72 | 160 | 70-2D | DRT2 | | 695.1 | 0.73 | 0.22 | 0.36 | 173 | 141 |



\end{document}